# “Negative Temperature Coefficient” Behavior in Hypergolic Bipropellant Combustion for Orbit-Maneuvering Rocket Engines: The Critical Role of Liquid-Phase Reactions

Haoyu Ding[a] and Peng Zhang[a, *]

a. Department of Mechanical Engineering, City University of Hong Kong, Hong Kong, China

* Email: penzhang@cityu.edu.hk

**Abstract**

In bipropellant hypergolic rocket engines for orbit maneuvering, combustion efficiency and specific impulse often exhibit a “negative temperature coefficient” behavior, decreasing as propellant temperature increases in a certain range. This phenomenon was reported before in the literature but remains to be physically interpreted. Employing a three-dimensional RANS simulation solver for Eulerian-Lagrangian spray combustion with liquid-phase reactions, the present study successfully reproduced and interpreted the phenomenon from the multi-stage combustion perspective, particularly revealing the critical role of liquid-phase reactions. In general, increasing the temperature of the propellants would promote their combustion. Still, increasing the temperature of the volatile oxidizer propellant enhances the liquid-phase reaction rate, thereby substantially promoting its vaporization. Consequently, the oxidizer propellant does not have sufficient penetration downstream to mix and react with the fuel propellant injected toward the combustor wall for cooling, resulting in reduced combustion completeness and, accordingly, reduced combustion efficiency and specific impulse. To substantiate these insights and validate the proposed theoretical guidance, we conducted parametric studies of various injection strategies and performed LES on representative test cases.

## Nomenclature

| | |
| --- | --- |
| $c$ | Specific heat capacity (J/(kg·K)) |
| $C$ | Mole concentration (mol/L) |
| $K$ | Thermal conductivity (J/(s·m·K)) |
| $m$ | Mass (kg) |
| $M$ | Reaction order |
| $Nu$ | Nusselt number |
| $P$ | Pressure (Pa) |
| $Pr$ | Prandtl number |
| $Re$ | Reynolds number |
| $T$ | Temperature (K) |
| $t$ | Time (s) |
| $U$ | Velocity magnitude (m/s) |
| $\boldsymbol{u}$ | Velocity vector (m/s) |
| $W$ | Molecular weight (mol/kg) |
| $\boldsymbol{x}$ | Position |
| $Y$ | Mass fraction |
| $\xi$ | Local mixture fraction |
| $\rho$ | Density ($kg/m^3$) |

**Parameters**

| | |
|---|---|
| $A_l$ | Liquid-phase reaction pre-exponential factor |
| $A_t$ | Throat area ($m^2$) |
| $c^*$ | Characteristic velocity (m/s) |
| $c^*_{th}$ | Theoretical characteristic velocity (m/s) |
| $C_D$ | Drag coefficient |
| $Ea_l$ | Liquid-phase reaction activation energy (J/mol) |
| $\boldsymbol{F}_{drag}$ | Drag force from surrounding gas (N) |
| $\boldsymbol{F}_v$ | Thrust (N) |
| $\boldsymbol{g}$ | Gravitational acceleration ($m/s^2$) |
| $h_C$ | Convective heat transfer coefficient ($J/(s \cdot m^2 \cdot K)$) |
| $I_{sp}$ | Specific impulse (s) |
| $k_l$ | Liquid-phase reaction rate constant |
| $k_{res}$ | Resolved turbulent kinetic energy |
| $k_{sgs}$ | Subgrid-scale turbulent kinetic energy |
| $n_p$ | Number of droplets per parcel |
| $P_c$ | Combustion chamber pressure (Pa) |
| $\dot{q}$ | Heat release rate of gas-phase reaction ($J/(m^3 \cdot s)$) |
| $q_m$ | Total propellant mass flow rate (kg/s) |
| $\dot{Q}_C$ | Reaction heat of liquid-phase reaction (J/s) |
| $\dot{Q}_{Conv}$ | Convective heat transfer (J/s) |
| $\dot{Q}_V$ | Latent heat of phase change (J/s) |
| $r_A$ | Liquid-phase pre-exponential factor ratio |
| $r_{Ea}$ | Liquid-phase activation energy ratio |
| $R$ | Resolved turbulent kinetic energy fraction |
| $R_c$ | Mass fraction of wall-colling fuel |
| $R_i$ | Specific gas constant for species $i$ (J/(kg·K)) |
| $R_u$ | Universal gas constant: 8.314 J/(mol·K) |
| $S_d$ | Surface area of the droplet ($m^2$) |
| $S_h$ | Source term of energy from droplet ($J/(m^3 \cdot s)$) |
| $S_\rho$ | Source term of mass from droplet ($kg/(m^3 \cdot s)$) |
| $\boldsymbol{S_u}$ | Source term of momentum from droplet (Pa) |
| $S_{Yi}$ | Source term of species from droplet ($kg/(m^3 \cdot s)$) |
| $U_t$ | Transverse velocity component (m/s) |
| $V_{cell}$ | Volume of computational cell ($m^3$) |
| $\alpha_{eff}$ | Effective thermal diffusivity ($m^2/s$) |
| $\eta_c$ | Combustion efficiency |
| $\mu_{eff}$ | Effective dynamic viscosity ($m^2/s$) |
| $\nu$ | Stoichiometric mass ratio |
| $\boldsymbol{\tau_{eff}}$ | Effective stress tensor (Pa) |
| $\varphi$ | Mass fraction of mixed droplets |
| $\omega$ | Liquid-phase reaction rate (mol/L·s) |
| $\dot{\omega}_i$ | Net production of $i$-th species ($kg/(m^3 \cdot s)$) |

**Subscripts**

| | |
|---|---|
| $d$ | Droplet property |
| $g$ | Gas property |
| $i$ | Gas phase species index |
| $j$ | Liquid phase species index |
| $l$ | Liquid property |
| st | Stoichiometric |

**Abbreviations**

| | |
|---|---|
| F | Fuel |
| O | Oxidizer |

# 1 Introduction

Satellite attitude and orbit control engines demand high reliability, multiple restart capability, and long operational life [1]. Their compact design restricts the combustion chamber to a very small volume, requiring the propellants to burn rapidly, stably, and completely. Hypergolic bipropellants are especially well suited to these conditions because the fuel and oxidizer ignite spontaneously upon contact, eliminating the need for a dedicated ignition system and thereby simplifying the engine, improving reliability, and enabling repeated in-orbit restarts [2-5]. In such confined chambers, combustion is highly sensitive to operating conditions, particularly the initial propellant temperature.

Over the past few decades, experimental data have repeatedly revealed a counterintuitive phenomenon: higher propellant temperature does not always enhance engine performance. Instead, combustion efficiency and specific impulse peak at an optimal temperature and degrade as the temperature rises further. Figure 1 presents the experimentally measured specific impulse data of two representative orbit-maneuvering rocket engines, the R-4D engine and the 490N engine, at different propellant temperatures [6, 7]. Increasing the propellant temperature eventually reduces the specific impulse of both engines. This “negative temperature coefficient (NTC)” behavior severely restricts the design of the thrusters and complicates the precise prediction of satellite operational life [8, 9]. The underlying physical mechanisms driving this unexpected efficiency drop at elevated propellant temperatures have remained a long-standing unresolved issue. Although several conjectures have been proposed over the years, such as the “popping” phenomenon induced by excessively rapid vaporization [10, 11], none have been numerically reproduced or convincingly substantiated.

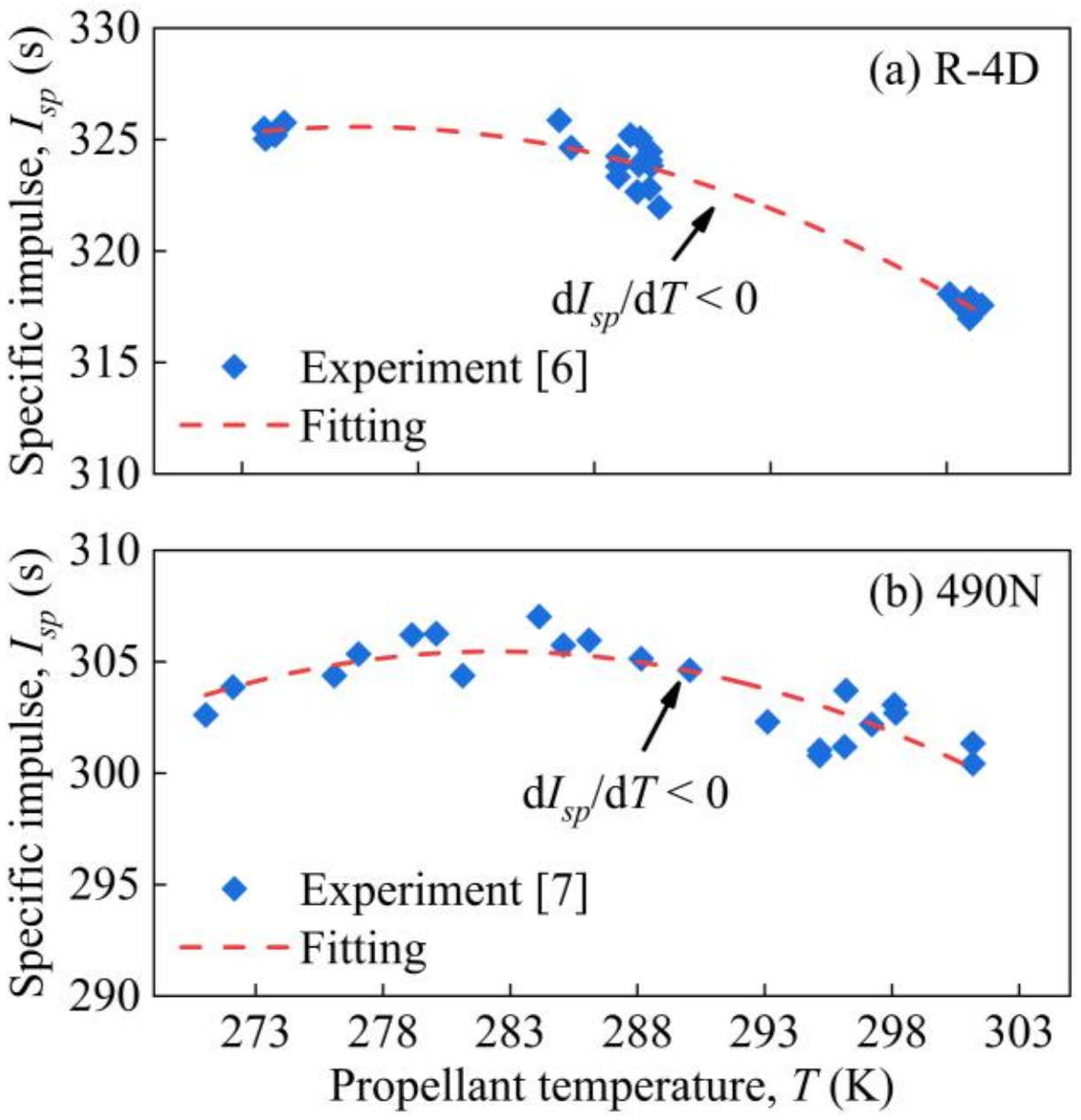

Fig.1. Experimentally measured specific impulse of the (a) R-4D [6] and (b) 490N [7] engines at various propellant temperatures shows a “negative temperature coefficient” behavior as $dI_{sp}/dT < 0$ in a certain range of temperature.

Numerical simulations have been extensively employed to reproduce the complex processes in a hypergolic engine, including the impingement of liquid oxidizer and fuel, followed by the atomization, collision, and liquid-phase reactions of droplets [12, 13]. A critical feature of hypergolic propellants is that the intense liquid-phase chemical reactions release a considerable amount of heat, which significantly promotes the evaporation and decomposition of the propellants [14-16]. However, most previous numerical studies on bipropellant thrusters either neglected the liquid-phase reactions or modeled them in simplified ways[17-29]. To address this critical research gap, an Eulerian-Lagrangian simulation OpenFOAM solver has been developed by the authors for multi-fuel spray combustion with finite-rate chemical reactions in both liquid and gas phases. The gas phase is solved in the Eulerian framework, while Lagrangian parcels represent the dispersed liquid droplets with variable temperature and composition. Each parcel is treated as a zero-dimensional homogeneous reactor with liquid-phase reactions. The preliminary results demonstrate that the simulation solver can be used to study advanced combustion systems with multiple fuels and liquid-phase reactions, because it correctly captures preferential evaporation, droplet dynamics, liquid-phase reactions, and chemically reacting two-phase flows [30].

The present study employs the in-house solver to conduct three-dimensional numerical simulations of a bipropellant rocket engine, which is a prototype of the 490N engine shown in Fig.1(b), to investigate the “NTC” behavior of combustion efficiency and specific impulse. The preliminary simulations reported in [30] inspired us to propose a hypothesis to explain the phenomenon from the perspective of multi-stage combustion by recognizing the critical role of liquid-phase reactions. As illustrated in Fig. 2, the central region of a hypergolic rocket engine typically features multiple sets of impinging oxidizer and fuel jets, whereas wall-cooling fuel jets are directed towards the outer chamber wall [31, 32]. This specific injection configuration creates an oxidizer-rich center and a fuel-rich periphery. Under the ideal design condition, as shown in Fig. 2(a), the excess oxidizer effectively penetrates to the periphery and reacts with the fuel there, resulting in a high combustion completeness. However, an increase in propellant temperature enhances the liquid-phase reactions, whose heat release accelerates oxidizer evaporation (the oxidizer typically possesses a higher saturation vapor pressure than the fuel). Consequently, the oxidizer does not have enough penetration to the periphery and tends to concentrate in the central region, leading to a deterioration in combustion completeness, as shown in Fig. 2(b). Capturing this behavior critically relies on modeling the liquid-phase reaction. The initial propellant temperature dictates the liquid-phase reaction rate, which governs the rate of local heat release and subsequent oxidizer evaporation. The primary goal of the present study is to substantiate the above hypothesis on the “NTC” behavior of the hypergolic bipropellant combustion.

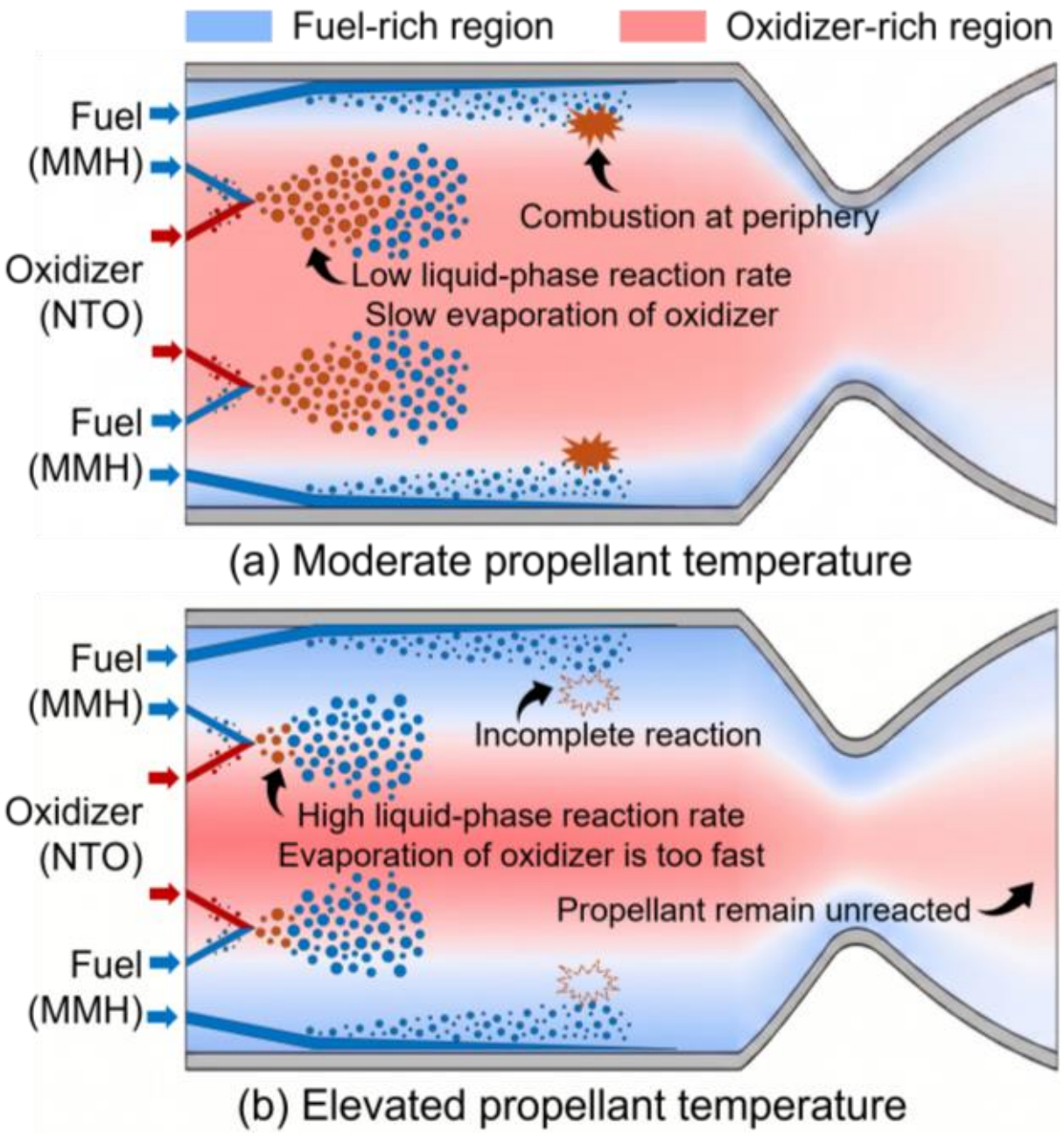

Fig.2. Schematic illustration of the variation in the spatial distribution of propellants with increasing propellant temperature. (a) Moderate propellant temperature (ideal condition): the oxidizer in the chamber combustor undergoes slow evaporation, enabling it to penetrate to the chamber periphery where it effectively mixes and reacts with the wall-cooling fuel. (b) Elevated propellant temperature (nonideal condition): the oxidizer evaporates rapidly and remains in the central region, failing to reach the periphery and resulting in a larger fraction of unreacted propellants.

It is worth noting that, although both the liquid-phase and gas-phase reactions are important for predicting the spatial distribution of chemical species, the combustion efficiency and specific impulse are thermochemical quantities that depend primarily on the combustion heat release and, in turn, on the overall combustion completeness, and they are less dependent on the detailed reaction pathways or individual reaction rates. This justifies the applicability of simplified liquid-phase and gas-phase reaction mechanisms in the present study to reduce computational costs and, more importantly, to focus on controlling physics without unnecessary computational complexity.

Another question about the proposed hypothesis is how much its validity relies on the temporal-spatial resolution of the flow structure and the propellant injection design in the engine combustion. LES is performed on representative test cases to validate the RANS simulations, as LES can capture finer flow details and turbulence-combustion interactions [33-35], allowing mixing and combustion processes to be represented more accurately. Moreover, parametric studies of various injection strategies are conducted to examine the generality of the proposed explanation for the “NTC” behavior. This paper is organized as follows. Section 2 outlines the computational methodologies, including the modelling of key physical processes. Section 3 analyzes the influence of liquid-phase reactions on the variation of combustion efficiency with propellant temperature, explains the underlying mechanisms, and discusses the LES results and the effects of varying injection strategies.

## 2 Computational methodology

An Eulerian–Lagrangian framework is employed to simulate the present two-phase combustion problem. The in-house OpenFOAM solver has been comprehensively validated across multiple application scenarios in our previous study [30]. Although both RANS and LES computations were used in the present study, most computations were conducted using RANS, which will be expatiated in this section. The computational methodology of LES will be described in the following Section.

### 2.1 Governing equations

The gas phase is treated as a continuum and solved by using an Eulerian approach, which solves the governing conservation equations for mass, momentum, energy, and species transport:

$$\frac{\partial \rho_g}{\partial t} + \nabla \cdot \left( \rho_g \boldsymbol{u}_g \right) = S_{\rho_g}, \tag{1}$$

$$\frac{\partial \left( \rho_g \boldsymbol{u}_g \right)}{\partial t} + \nabla \cdot \left[ \rho_g \boldsymbol{u}_g \boldsymbol{u}_g \right] + \nabla P_g - \nabla \cdot \left( \boldsymbol{\tau}_{\boldsymbol{eff}} \right) = \rho_g \mathbf{g} + \boldsymbol{S}_{\boldsymbol{u}}, \tag{2}$$

$$\frac{\partial \left( \rho_g h \right)}{\partial t} + \nabla \cdot \left( \rho_g \boldsymbol{u}_g h \right) - \frac{\partial P_g}{\partial t} = \nabla \cdot \left( \alpha_{eff} \nabla h \right) + \rho \left( \boldsymbol{u}_g \cdot \mathbf{g} \right) + S_h + \dot{q}, \tag{3}$$

$$\frac{\partial \left( \rho_g Y_{g,i} \right)}{\partial t} + \nabla \cdot \left( \rho_g \boldsymbol{u}_g Y_{g,i} \right) = \nabla \cdot \left[ \mu_{eff} \nabla \left( \rho_g Y_{g,i} \right) \right] + \dot{\omega}_i + S_{Y_i}, \tag{4}$$

where $\rho_g$, $\boldsymbol{u}_g$, and $P_g$ is the gas-phase density, velocity vector, and pressure, respectively. $\boldsymbol{\tau}_{\boldsymbol{eff}}$ denotes the effective stress tensor, closed by the $k$-$\varepsilon$ turbulence model in RANS and by a dynamic k-equation subgrid-scale model in LES [36, 37]. $\mathbf{g}$ is the gravitational acceleration, which is however insignificant in the present problem, $h$ is the gas-phase total sensible enthalpy, $\alpha_{eff}$ is the effective thermal diffusivity, $Y_{g,i}$ is the mass fraction of specie $i$, $\mu_{eff}$ is the effective dynamic viscosity, $S_{\rho_g}$, $\boldsymbol{S}_{\boldsymbol{u}}$, $S_h$, and $S_{Y_i}$ are the source terms of mass, momentum, energy, and species from the Lagrangian particles, $\dot{q}$ is the heat release rate from gas-phase reaction, and $\dot{\omega}_i$ is the net production of the $i$-th species. To account for the turbulence-chemistry interactions in this process, the Partially Stirred Reactor (PaSR) model is employed [38], which considers both the mixing and chemical reaction time scales in determining the effective gas-phase reaction rate.

The thermodynamic state of the gas phase is closed using the ideal gas law for mixtures:

$$P_g = \rho_g T_g \sum_i Y_{g,i} R_i, \tag{5}$$

where $R_i = R_u / W_i$ is the specific gas constant of species $i$, with $R_u$ denoting the universal gas constant, $W_i$ the molecular weight of species $i$, and $T_g$ the local gas-phase temperature.

Droplet trajectories are computed using the Lagrangian Particle Tracking (LPT) method [39], with the equation of motion given by:

$$\frac{d\boldsymbol{u}_d}{dt}=\frac{C_D}{\tau_d}\frac{Re_d}{24}\left(\boldsymbol{u}_g-\boldsymbol{u}_d\right), \tag{6}$$

where $\boldsymbol{u}_d$ is the velocity vector of the droplet, $Re_d$ and $\tau_d$ are the Reynolds number and characteristic time of the droplet, respectively, and $C_D$ is the drag coefficient given by:

$$C_D=\begin{cases}24\left(1+\frac{1}{6}Re_d^{2/3}\right), Re_d\leq 1000\\ \qquad\qquad 0.424, Re_d>1000\end{cases}. \tag{7}$$

The mass change of species $j$ in the multicomponent droplet over the time step $dt$ is calculated by:

$$\frac{dm_{d,j}}{dt}=\dot{m}_{d,j}, \tag{8}$$

where $\dot{m}_{d,j}$ is the mass change rate of species $j$, which is generated by both phase change and liquid-phase reactions: $\dot{m}_{d,j}=\dot{m}_{d,j}^{V}+\dot{m}_{d,j}^{C}$. The mass fraction of each species in the droplet is calculated by:

$$Y_{d,j}=\frac{m_{d,j}}{m_d}, \tag{9}$$

The droplet’s temperature change results from the heat absorbed during phase change ($\dot{Q}_V$), the heat generated by liquid-phase reactions ($\dot{Q}_C$), and the convective heat exchange with the surrounding airflow ($\dot{Q}_{Conv}$). Therefore, the temperature change of the droplet a is calculated by:

$$c_d\frac{dT_d}{dt}=\frac{\dot{Q}_{Conv}+\dot{Q}_V+\dot{Q}_C}{m_d}, \tag{10}$$

where $c_d$ represents the droplet’s specific heat capacity. The convective heat transfer $\dot{Q}_{Conv}$ is calculated by:

$$\dot{Q}_{Conv}=h_c S_d\left(T_g-T_d\right), \tag{11}$$

where $S_d$ is the surface area of the droplet, $h_c\equiv\frac{Nu\cdot K}{D_d}$ is the convective heat transfer coefficient, in which $Nu$ is the Nusselt number calculated as $Nu=2.0+0.6Re_d^{\frac{1}{2}}Pr^{\frac{1}{3}}$ by the Ranz-Marshall model [40].

$Pr=\frac{c_d \mu}{K}$ is the Prandtl number, $K$ is the thermal conductivity.

The mass change, momentum change, and temperature change of the droplet are all transferred to the gas phase through source terms, with the expressions as follows:

$$
\begin{gathered}
S_{\rho_g}=-\frac{1}{V_{cell}}\sum_{parcels} n_p \sum_i \dot{m}_{d,i} \\
S_{\boldsymbol{U}}=-\frac{1}{V_{cell}}\sum_{parcels} n_p \left[\boldsymbol{F}_{drag}+\boldsymbol{u}_p \sum_i \dot{m}_{d,i}\right] \\
S_h=-\frac{1}{V_{cell}}\sum_{parcels} n_p \left(\dot{Q}_{Conv}+\sum_i \dot{m}_{d,i} h_{s,i}\right) \\
S_{Y_i}=-\frac{1}{V_{cell}}\sum_{parcels} n_p \dot{m}_{d,i}
\end{gathered}, \tag{12}
$$

where $n_p$ is the number of droplets per parcel, and the summation over parcels accounts for all parcels in the cell. $V_{cell}$ is the cell volume, $h_{s,i}$ is the sensible enthalpy of species $i$, and $\boldsymbol{F}_{drag}$ is the drag force from the surrounding gas. The negative sign ensures that the parcel mass decrease corresponds to a positive mass addition to the gas phase. $\dot{m}_{d,i}$ is the total mass transfer rate of gaseous species $i$ from the droplet to the carrier gas phase, which is generated by both liquid-phase reactions and phase change.

## 2.2 Computational domain and discretization of Eulerian phase

The computational domain is based on a prototypical 490N bipropellant rocket engine utilizing monomethylhydrazine (MMH) and nitrogen tetroxide (NTO) as the fuel and oxidizer [7]. The global fuel and oxidizer mass flow rates are set to 7.5 g/s and 12.0 g/s, respectively, corresponding to an overall oxidizer-to-fuel (O/F) ratio of 1.6. Figure 3(a) illustrates the geometry of the thruster, which encompasses the combustion chamber, converging section, and a portion of the diverging section. The combustion chamber has a length of 24 mm and a diameter of 45 mm. Since the flow downstream of the throat is supersonic, the downstream conditions do not influence the upstream flow field. Accordingly, the nozzle in the present simulation is shorter than that of the actual engine, with throat and exit diameters of 20 mm and 60 mm, corresponding to an expansion ratio of 9. The engine employs multiple pairs of impinging jets of fuel and oxidizer, supplemented by outer fuel streams for wall-cooling of the chamber [31, 32]. Due to the $C_8$ symmetry of the engine design, one-eighth of the full annular geometry was used in the simulation with the periodic boundary condition. The baseline mesh resolution for RANS simulations is approximately $\Delta_0 = 0.5$ mm, which is significantly finer than the mesh typically used in similar combustion simulations [26, 30].

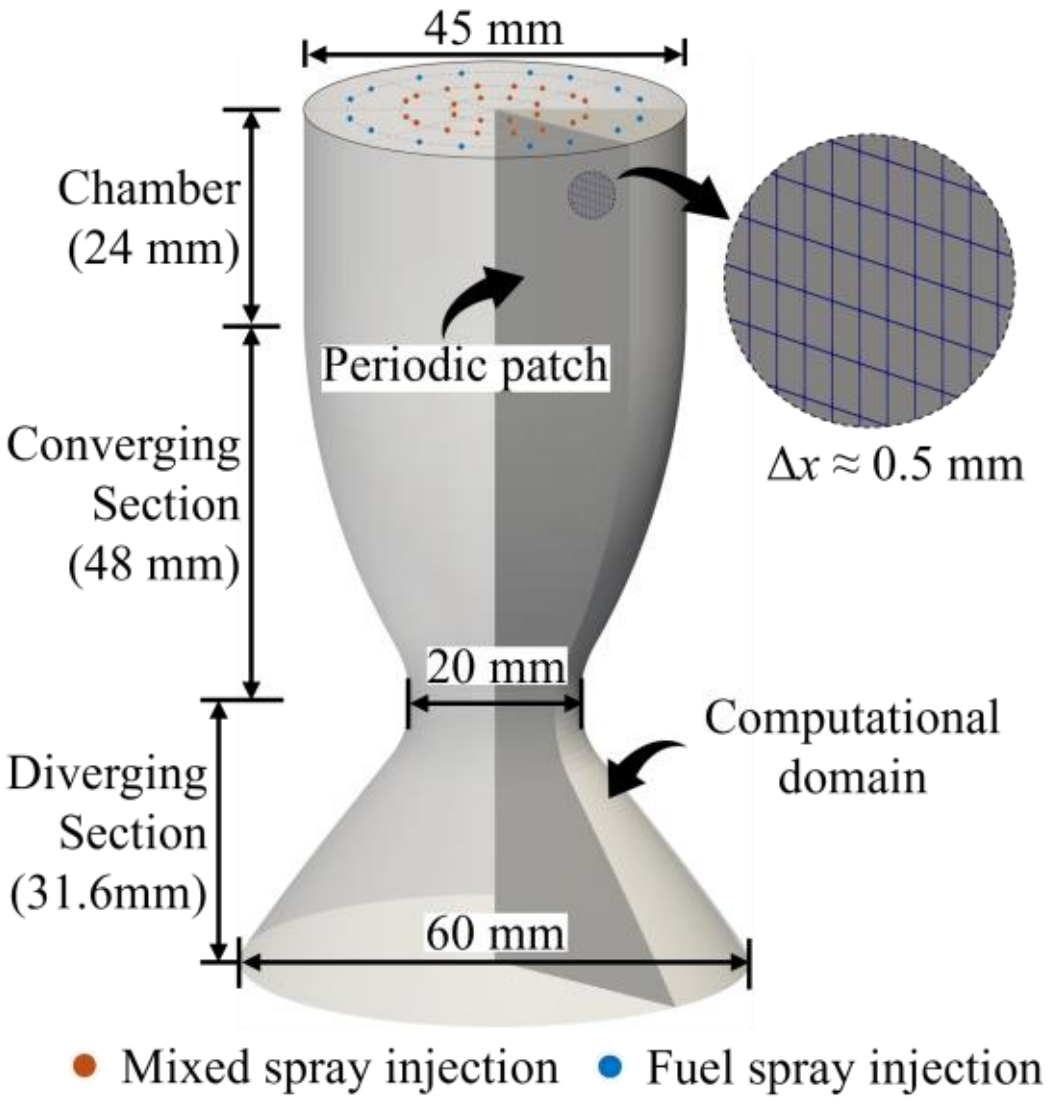

Fig.3. Computational domain: 1/8 periodic sector of the engine, with propellant injection locations indicated. Grid sizes in the upstream chamber are 0.5 mm for RANS.

The solver uses first-order upwind discretization for convective terms to maintain stability in RANS [41]. A non-reflecting boundary condition is applied at the computational outlet to suppress spurious acoustic wave reflections generated by the supersonic flow at the exit patch. This study focuses on the flow and mixing in the combustion chamber, not on the small vortices very close to the wall. Therefore, we use wall functions to model the near-wall boundary layer in the present simulations [36, 42].

## 2.3 Boundary condition of Lagrangian phase: propellant injection model

In the real engine, propellants are injected into the combustion chamber as liquid jets. A portion of the fuel is directed toward the chamber wall for cooling, while the remainder impinges with the oxidizer jets to achieve mixing and atomization. Since fully resolving this complex impingement process is extremely complicated and computationally expensive even under cold flow conditions [43, 44], many previous studies [17, 26, 29] ignored the primary atomization processes and simply treated the droplet cloud generated by jet impingement as mixed sprays directly injected from the impingement points. In the present simulations, we followed the same simplified model of propellant injection, and we further allowed the droplets to contain both fuel and oxidizer and therefore liquid-phase reactions. As depicted in Fig. 4(a), the injection positions follow a concentric multi-circle configuration, where the sprays in the inner and middle circles are fuel-oxidizer mixed sprays produced by jet impingement. Each spray is associated with an independent local coordinate system, in which the Z-axis aligns with the primary injection direction and the origin is located at the impingement position.

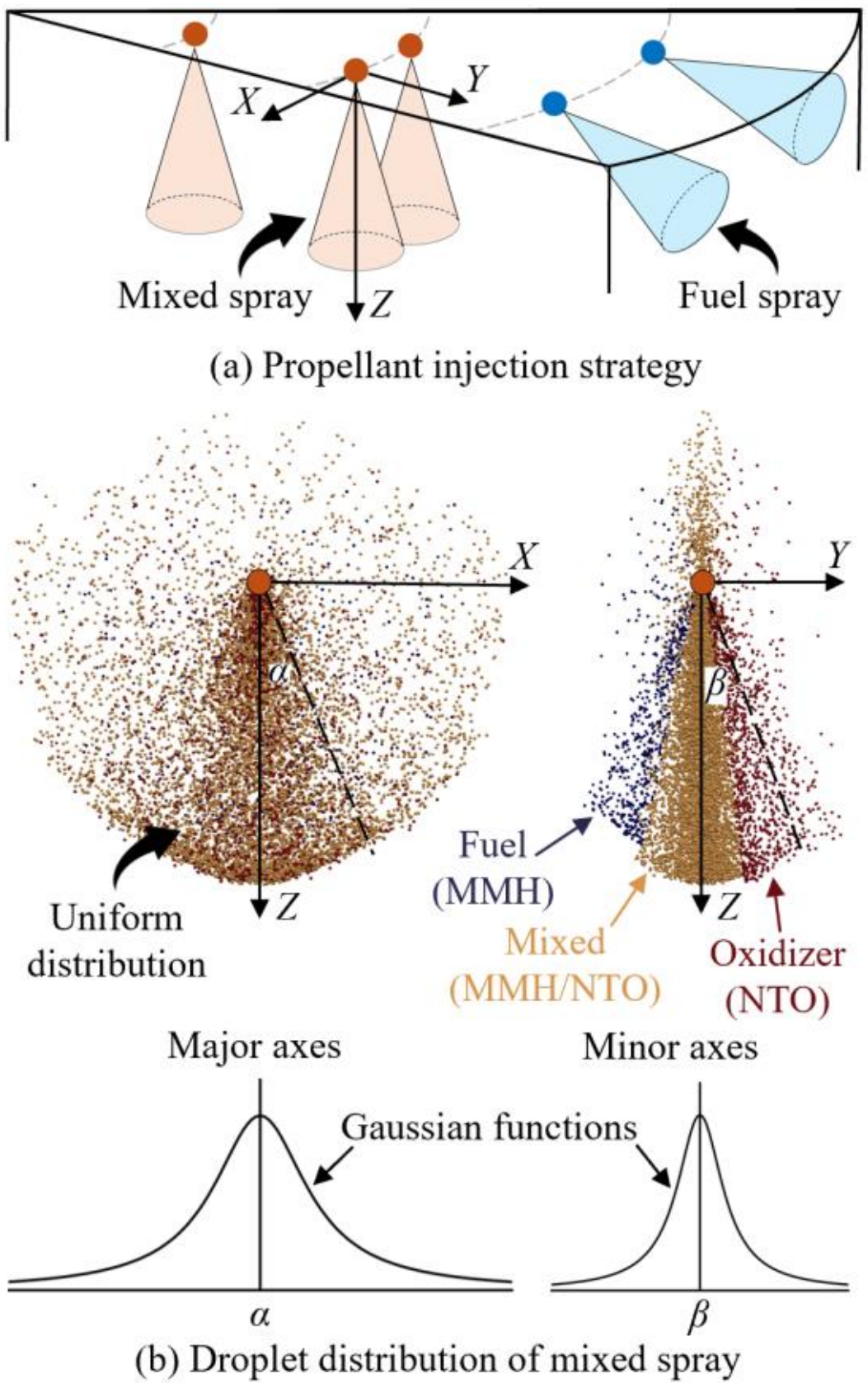

Fig.4. (a) Propellant injection strategy; (b) Schematic of the local mass flux distribution along the major and minor axes, characterized by two Gaussian functions. Mixed droplets occupy the center along the minor axis, with oxidizer and fuel on either side.

The state of the injected droplet ensemble is described by a joint probability density function (PDF) over the phase-space variables ($\boldsymbol{x}_d$, $\boldsymbol{u}_d$, $D_d$, $T_d$, $Y_{d,F}$), where $\boldsymbol{x}_d$ and $\boldsymbol{u}_d$ denote the droplet position and velocity vectors, while $D_d$, $T_d$, and $Y_{d,F}$ are the droplet diameter, temperature, and fuel mass fraction, respectively. At each injection point $\boldsymbol{x}_d$, $T_d$ of droplets is prescribed, while $Y_{d,F}$ ($Y_{d,O}=1-Y_{d,F}$) is assigned based on $\boldsymbol{u}_d$ such that there are three conic regions of fuel droplets, mixture droplets, and oxidizer droplets. Consequently, the stochastic variables at injection are reduced to $\boldsymbol{u}_d$ and $D_d$. Assuming statistical independence between velocity and droplet size, the joint PDF for each spray is expressed as $f(\boldsymbol{u}_d, D_d) = g(\boldsymbol{u}_d)h(D_d)$. The velocity PDF, $g(\boldsymbol{u}_d)$, is described by two Gaussian functions derived from experimental data [45] with a mean velocity of 20m/s, while the size PDF, $h(D_d)$, is modeled as a Rosin–Rammler distribution [46] with a mean diameter of 45μm.

Within the mixed spray generated by impinging jets, the mixture varies from fuel-rich to oxidizer-rich along the minor axis, while remaining uniform along the major axis [47, 48]. As shown in Fig.4(b), to represent this mixing variation, the current injection model adopts a three-zone distribution: pure fuel and pure oxidizer droplets are placed on opposite sides, while pre-mixed droplets occupy the center of the spray. The ratio of the mass flow rate of the pre-mixed droplets to the total mass flow rate of the mixed spray is prescribed as $\varphi$. It is important to note that the actual mixing process in impinging-jet atomization is significantly more complex. More comprehensive spray models that resolve finer-scale mixing mechanisms will be developed and validated in future work.

## 2.4 Gas-phase and liquid-phase reaction mechanisms

As the present investigation focuses on propellant mixing behavior, both liquid- and gas-phase reactions are modeled using simplified reaction mechanisms to capture the key heat release features of MMH/NTO. The gas-phase reaction is modeled using a one-step global mechanism: $CH_3NHNH_2+0.8N_2O_4 \rightarrow 0.8CO+1.8N_2+0.2CO_2+2H_2O+H_2$. The reaction rate is expressed as $\omega_g=k_g C_{F,g}^{M_{F,g}} C_{O,g}^{M_{O,g}}$, where $C_{F,g}$ and $C_{O,g}$ denote the local molar concentrations of fuel and oxidizer in the gas phase, and $M_{F,g} = 1.0$ and $M_{O,g} = 0.8$ are the corresponding reaction orders. The rate constant is given by the Arrhenius expression $k_g = A_g e^{-Ea_g/R_uT_g}$, where $A_g$ is the pre-exponential factor and $Ea_g$ is the activation energy.

As illustrated in Fig. 5, the liquid-phase reaction is modeled in mixed droplets containing both fuel and oxidizer, with each droplet treated as a homogeneous reactor. The liquid-phase reaction follows the same one-step global mechanism as the gas-phase reaction, consuming liquid reactants while generating gaseous products. The reaction rate is given by $\omega_l=k_l C_{F,l}^{M_{F,l}} C_{O,l}^{M_{O,l}}$, where $C_{F,l}$ and $C_{O,l}$ denote the local molar concentrations of fuel and oxidizer within the droplet, and $M_{F,l} = 1.0$ and $M_{O,l} = 1.0$ are the corresponding reaction orders. The rate constant is given by $k_l = A_l e^{-Ea_l/R_uT_d}$, where $A_l$ is the pre-exponential factor, and $Ea_l$ is the activation energy. The heat released by the exothermic liquid-phase reaction accelerates the droplet temperature rise and enhances the vaporization of both fuel and oxidizer.

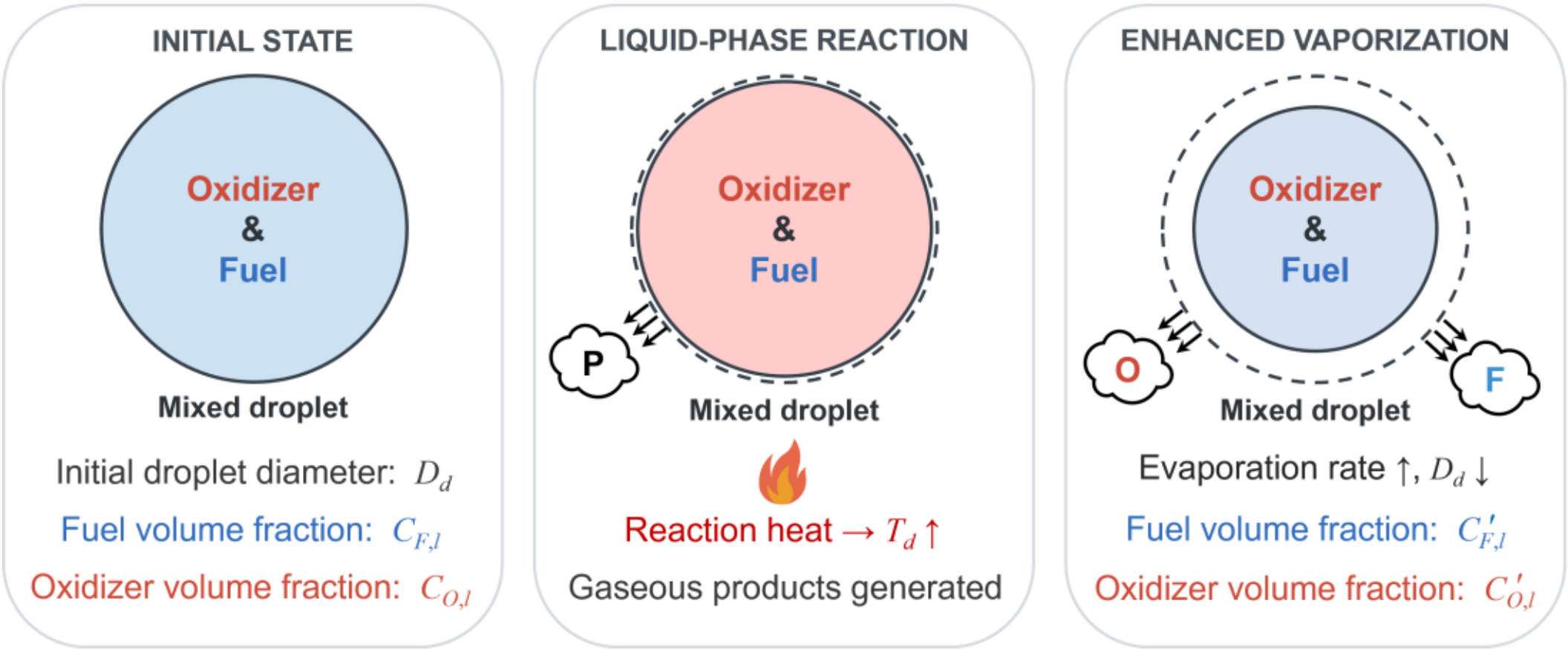

Fig. 5. Schematic diagram of liquid-phase reaction and vaporization of propellant in a mixed droplet: the exothermic liquid-phase reaction elevates droplet temperature, promotes propellant vaporization, and produces gaseous products.

These simplified mechanisms are capable of reproducing the thermodynamic results under the current operating conditions, which is sufficient for the present purpose. Table 1 compares the pressure, temperature, and Mach number obtained in the benchmark case with the equilibrium predictions from NASA CEA (Chemical Equilibrium with Applications) at three key locations [49]. In the benchmark case, the kinetic parameters are set as follows: for the liquid-phase reaction, $A_l = 8.0 \times 10^{10}\ (\mathrm{mol/L})^{-1} \cdot \mathrm{s}^{-1}$ and $Ea_l = 5.0 \times 10^4$ J/mol; for the gas-phase reaction, $A_g = 2.0 \times 10^9\ (\mathrm{mol/L})^{-0.8} \cdot \mathrm{s}^{-1}$ and $Ea_g = 5.0 \times 10^4$ J/mol. The present results closely approach the CEA predictions, and the slightly lower chamber pressure and temperature are primarily attributed to the incomplete combustion of a small fraction of the propellant. Detailed reaction mechanisms for hypergolic propellant systems have been well established in our previous studies and by other researchers [21, 23, 26, 50]. The incorporation of detailed reaction mechanisms into the present solver will be pursued in future work to further enhance its predictive capability.

Table 1 Comparison of the present computational results with NASA CEA predictions at the chamber, throat, and exit for thermodynamic validation of the present reaction mechanism.

| | Pressure (MPa) | | | Temperature (K) | | | Mach number | | |
| --- | --- | --- | --- | --- | --- | --- | --- | --- | --- |
| | Present | CEA | Errors | Present | CEA | Errors | Present | CEA | Errors |
| Chamber | 0.83 | 0.85 | 2% | 3175 | 3289 | 3% | 0 | 0 | 0% |
| Throat | 0.47 | 0.48 | 2% | 2855 | 2955 | 3% | 1 | 1 | 0% |
| Exit | 0.12 | 0.11 | 5% | 1454 | 1422 | 2% | 3.19 | 3.31 | 4% |

# 3 Results and Discussion

## 3.1 “NTC” and “NTD” Behavior

Combustion efficiency ($\eta_c$) and specific impulse ($I_{sp}$) are two key performance metrics for assessing the thermodynamic and propulsive effectiveness of rocket engines. The combustion efficiency is defined as the ratio of the actual characteristic velocity ($c^*$) to its theoretical value under ideal complete combustion: $\eta_c = c^*/c_{th}^* = (p_c A_t/q_m)/c_{th}^*$, where $p_c$ is the chamber pressure, $A_t$ is the throat area, $q_m$ is the total propellant mass flow rate, and $c_{th}^*$ is the theoretical characteristic velocity at thermochemical equilibrium [49]. The specific impulse quantifies thrust production per unit propellant consumption: $I_{sp} = \boldsymbol{F}_v/(q_m \boldsymbol{g})$, where $\boldsymbol{F}_v$ is the thrust. It should be noted that the computational domain in the present simulations terminates at a nozzle section with an area ratio of 9, which is smaller than the actual area ratio of 22. To obtain the true specific impulse, the flow properties are extrapolated to the actual nozzle exit using a one-dimensional adiabatic isentropic expansion model.

The experimental data used for model validation are from the study by Zhou et al. [7], who conducted extensive hot-fire tests to evaluate the performance of a 490N bipropellant thruster across a range of propellant temperatures (specifically varying the oxidizer temperature $T_O$). As shown in Fig. 6, the present RANS predictions exhibit good agreement with experimental measurements for both combustion efficiency and specific impulse over the investigated temperature range. Due to the high computational cost of LES, only three representative cases with $T_O$= 263 K, 293 K, and 323 K were calculated. Combustion efficiency and specific impulse from LES closely match those from RANS, demonstrating consistency between the two approaches for global performance metrics. The liquid-phase reaction model plays a critical role in successfully reproducing the “NTC” behavior, and more specifically the non-monotonic temperature dependence (“NTD” behavior) of the 490N engine. The underlying mechanisms will be elaborated in the next section.

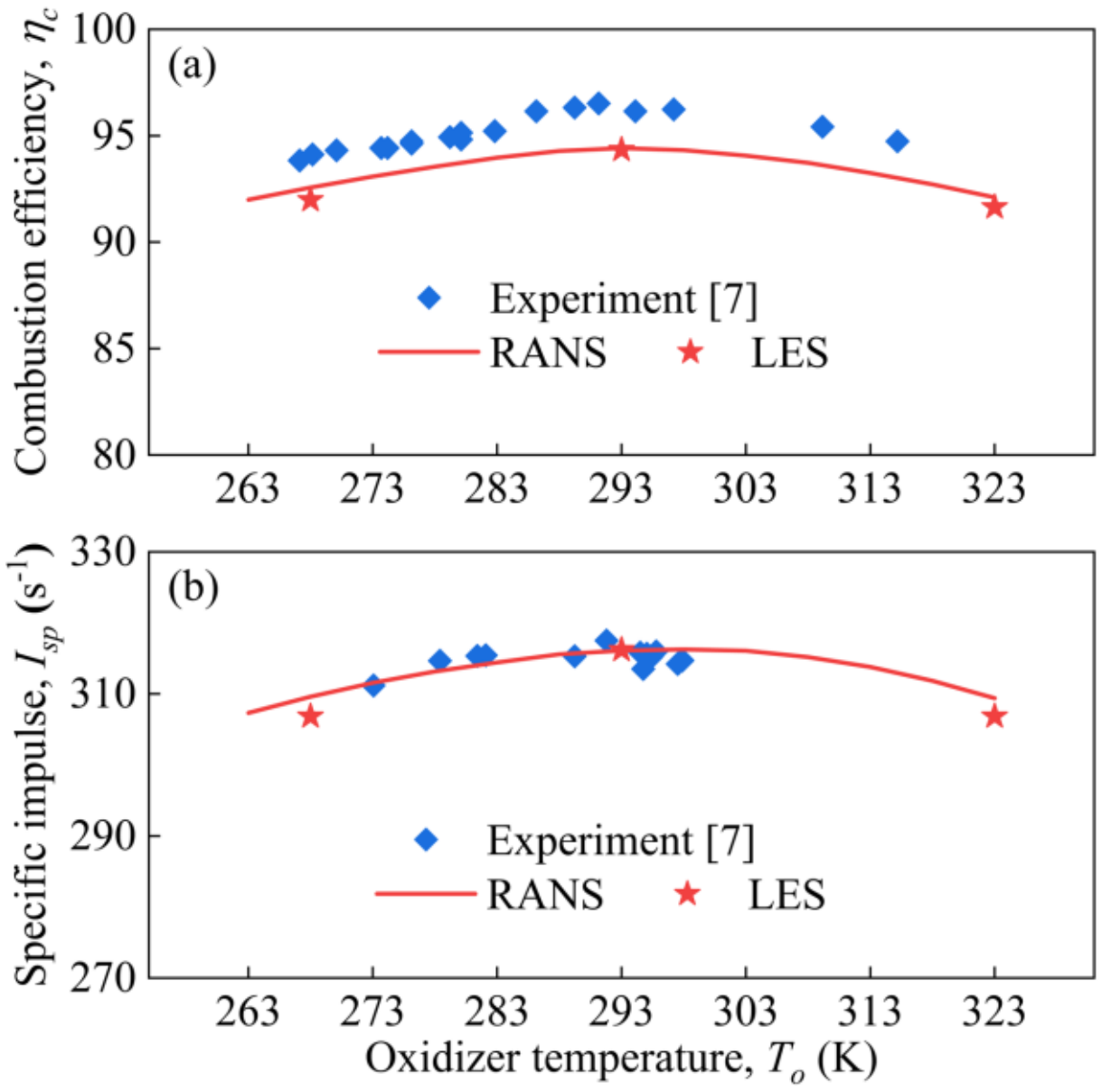

Fig.6. Comparison of predicted (both RANS and LES) and measured (a) combustion efficiency and (b) specific impulse as functions of oxidizer temperature. The experimental data are sourced from Zhou et al. [7]. For the liquid-phase reaction, $A_l = 8.0×10^{10}$ $(mol/L)^{-1}·s^{-1}$ and $Ea_l = 5.0×10^4$ J/mol; For the gas-phase reaction, $A_g = 2.0×10^9$ $(mol/L)^{-0.8}·s^{-1}$ and $Ea_g = 5.0×10^4$ J/mol.

## 3.2 Influence of Chemical Kinetic Parameters of Liquid-phase Reactions

To examine the influence of the liquid-phase reaction on the “NTC” and “NTD” behavior, nine groups of computational cases are conducted by varying the liquid-phase activation energy ($Ea_l$) and pre-exponential factor ($A_l$), as displayed in Fig. 7. Using the parameters used in producing the results in Fig. 6 as a benchmark, dimensionless ratios $r_A=A_l/A_{l,0}$ and $r_{Ea}=Ea_l/Ea_{l,0}$ are defined to characterize the variation of the liquid-phase pre-exponential factor and activation energy.

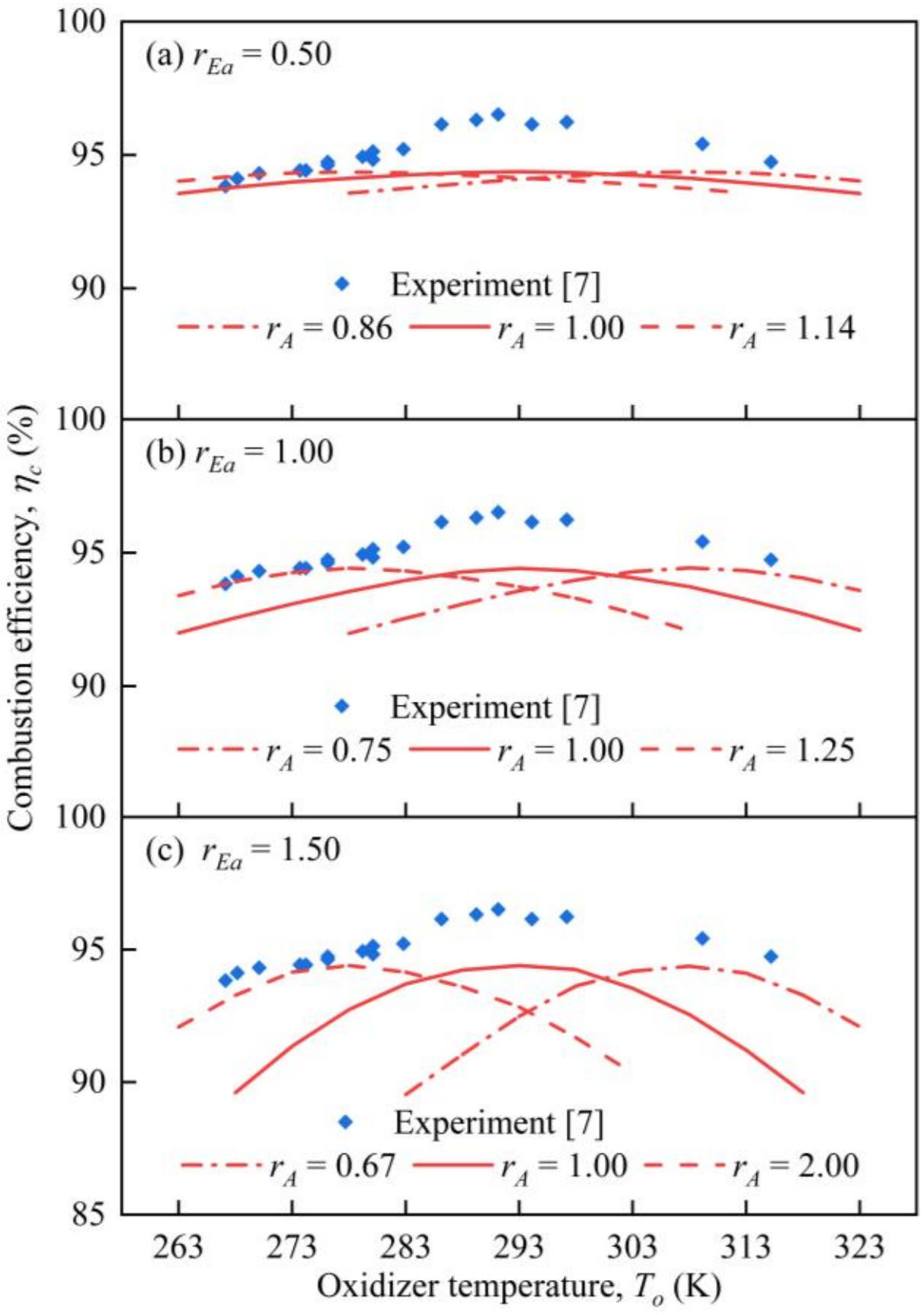

Fig.7. Parametric study on liquid-phase reaction parameters: effects of activation energy $Ea_l$ and pre-exponential factor $A_l$ on the NTC phenomenon. (a) $r_{Ea}$ = 0.5 with three different $r_A$ values (0.86. 1.00 and 1.14), (a) $r_{Ea}$ = 1.0 with three different $r_A$ values (0.75. 1.00 and 1.25), (a) $r_{Ea}$ = 1.5 with three different $r_A$ values (0.67. 1.00 and 2.00).

## 3.3 Physical interpretation: incomplete combustion caused by insufficient periphery mixing

### 3.3.1 Axial progression of the combustion process

Figure 8 presents the computational results under the ideal condition ($T_O$ = 293 K), corresponding to the maximum combustion efficiency. The figure shows the spatial distributions of the oxidizer (NTO), fuel (MMH), and representative product ($H_2O$) on various cross sections, along with the corresponding temperature contours. The residual NTO and MMH exhibit distinct spatial segregation: MMH predominantly resides in the peripheral region, whereas NTO concentrates more in the central region near the axis. Consequently, regions with high concentrations of unreacted propellants have lower temperatures. The area-averaged axial profiles of species and temperature in Fig. 8(e) reveal that, in the most upstream region, the NTO mass fraction is notably higher than that of MMH, as the lower boiling point of NTO results in its earlier evaporation. In the downstream region, the temperature rises rapidly within the chamber section, exceeding 3000 K before the converging section. Subsequently, a sharp temperature drop occurs near the throat as the reacting flow accelerates to transonic speeds. These spatial and axial distributions collectively indicate that the propellant evaporation, mixing, and combustion are predominantly confined to the chamber section, with the subsequent flow development primarily being governed by the converging-diverging nozzle.

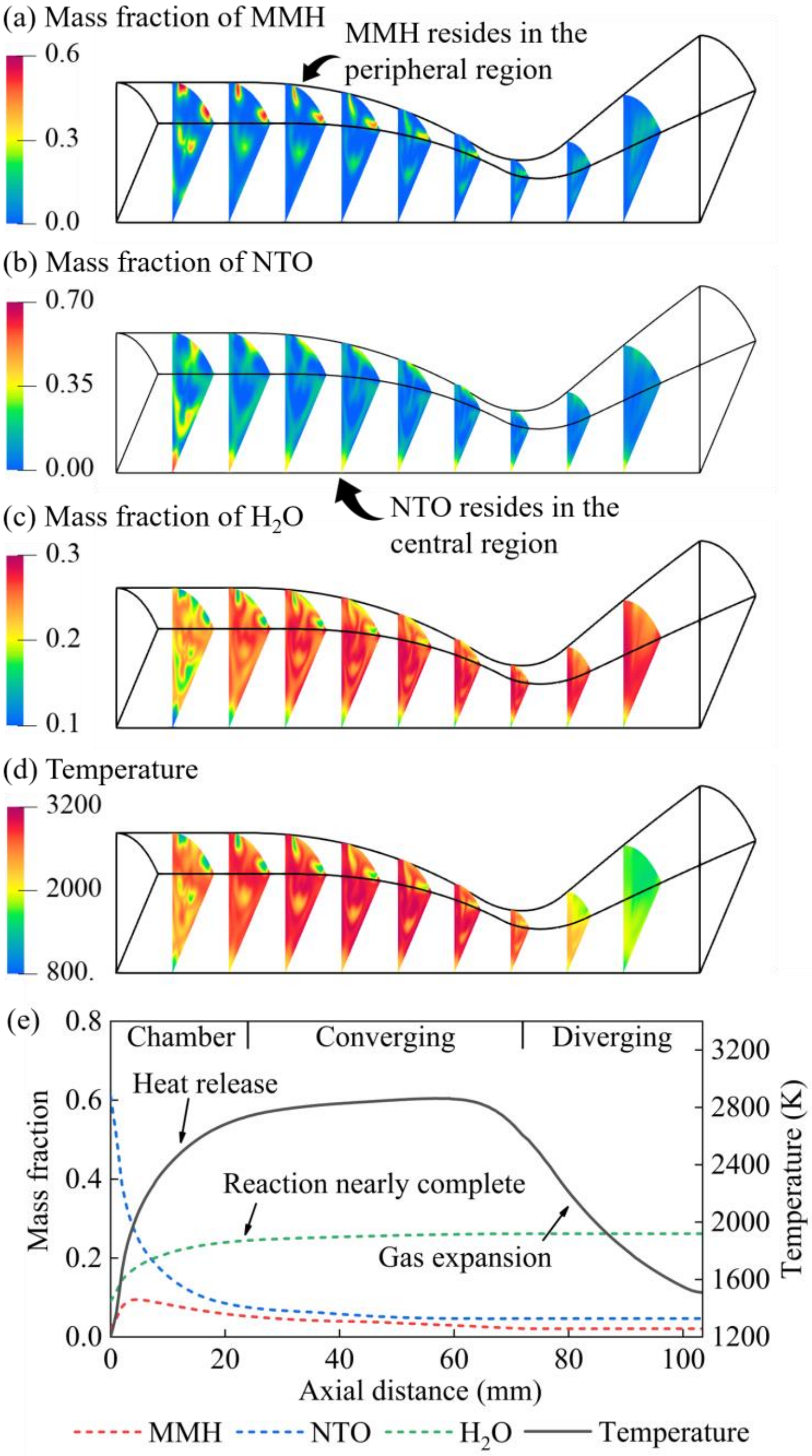

Fig.8. Distributions of (a) fuel (MMH), (b) oxidizer (NTO), (c) product ($H_2O$) mass fractions, and (d) temperature on various cross sections; (e) area-averaged profiles along the axial direction under the ideal condition ($T_O = 293$ K). Propellant mixing and combustion are essentially complete before the converging section, and the downstream flow is primarily controlled by the converging-diverging geometry.

### 3.3.2 Three-dimensional flow structures

Figure 9(a) illustrates the three-dimensional streamlines within the combustion chamber under the ideal condition ($T_O$ = 293 K). In the upstream region, the flow velocity remains relatively low, with streamlines exhibiting significant transverse components driven by the momentum of the injected droplets. As the flow enters the converging section, the velocity increases rapidly, and the streamlines progressively align with the axial direction, becoming predominantly axial downstream. To quantify this transition, Figure 9(b) presents the axial distribution of the ratio between the transverse velocity component ($U_t$) and the total velocity magnitude ($U$), along with two-dimensional streamlines at different cross-sections. In the upstream chamber region, transverse flow dominates, promoting effective mixing between the fuel and oxidizer streams. However, at the end of the chamber section, the ratio $U_t/U$ reaches its minimum value, indicating that the transverse velocity becomes negligibly small and the flow transitions to a nearly axial pattern. Constrained by the nozzle geometry, the flow in the converging section is directed inward from the wall toward the central axis, whereas in the diverging section, it reverses direction, moving outward from the center toward the periphery.

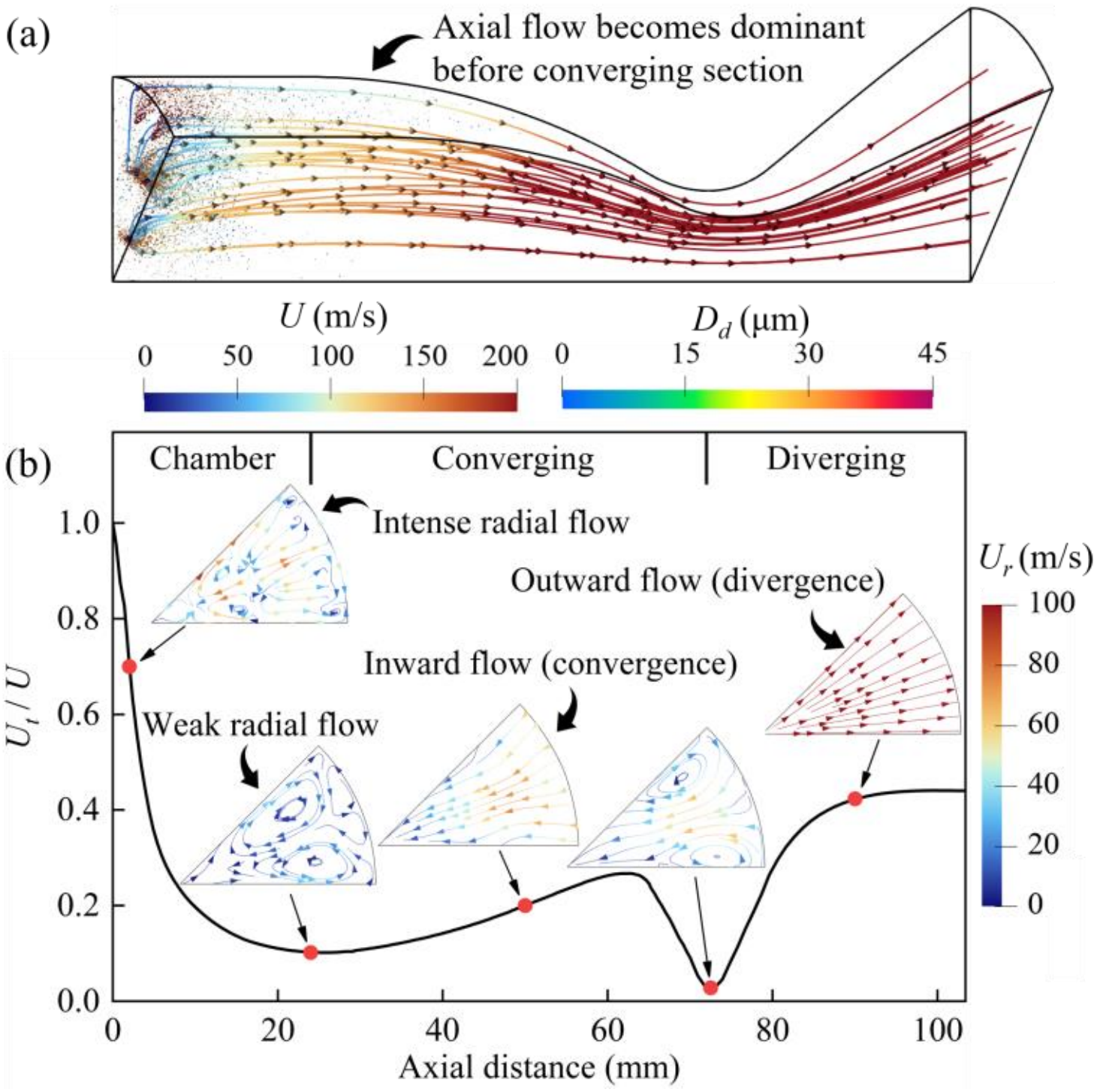

Fig.9. (a) 3D streamlines and propellant droplet distribution and (b) axial variation of the ratio of transverse velocity component to total velocity magnitude ($U_t/U$) with 2D transverse streamlines on key cross sections under the ideal condition ($T_O$ = 293 K). The mixing-driving transverse flow decays to a negligible value before entering the converging section, resulting in limited contribution to subsequent transverse mixing.

### 3.3.3 Effect of oxidizer temperature

Owing to the multi-stage combustion characteristics of the present engine combustor, the mixing of oxidizer and fuel in the combustion chamber plays a decisive role in combustion completeness. To visualize this local mixing process, we defined a mixture fraction as: $\xi = (\nu Y_F - Y_O + 1)/(\nu + 1)$, where $Y_F$ and $Y_O$ are the local mass fractions of fuel and oxidizer, and $\nu$ is the stoichiometric mass ratio with the value of 1.6 in the present study. Under ideal stoichiometric mixing conditions, this mass ratio yields a stoichiometric mixture fraction of $\xi_{st} \approx 0.38$.

Figure 10 shows the distributions of mixture fraction and temperature in the injector at different oxidizer temperatures ($T_O$). The solid white lines in the temperature contours represent the stoichiometric mixture fraction location ($\xi = \xi_{st}$). Figure 10(a) and (b) correspond to relatively lower $T_O$ of 263 K and 278 K, respectively. At these conditions, the reduced liquid-phase reaction rate leads to insufficient heat release within the droplets, delaying their temperature rise and subsequent vaporization. This delayed vaporization prevents effective propellant mixing in the upstream region, where mixing primarily takes place, thereby reducing the overall combustion efficiency. Figure 10(c) represents the ideal condition ($T_O = 293$ K), which achieves the highest combustion efficiency. At this condition, the moderate liquid-phase reaction rate ensures that the propellant is sufficiently vaporized and mixed before entering the converging section. As $T_O$ increases to 308 K and 323 K (Figs. 10(d) and 10(e)), the elevated liquid-phase reaction rate leads to a rapid temperature rise within the droplets and, consequently, faster oxidizer vaporization. The rapidly vaporized oxidizer accumulates in the central region, failing to diffuse effectively toward the periphery to mix and react with the excess fuel, ultimately reducing the overall combustion efficiency.

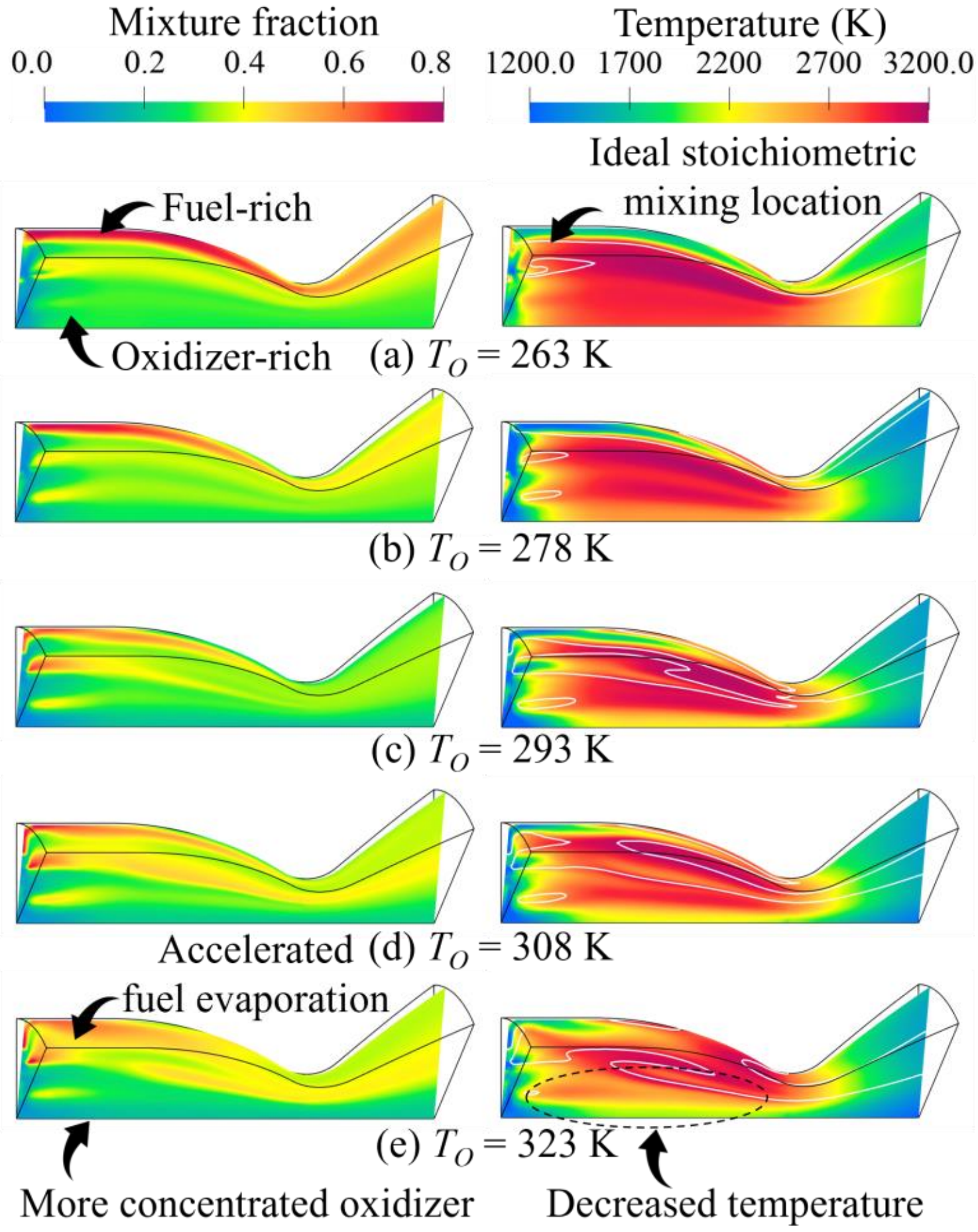

Fig.10. Distributions of mixture fraction and temperature under different oxidizer temperatures $T_O$ from RANS simulations: (a), (b) nonideal conditions with lower $T_O$; (c) ideal condition with moderate $T_O$; (d), (e) nonideal conditions with higher $T_O$. The solid white lines in the temperature contours represent the stoichiometric mixture fraction location ($\xi = \xi_{st} \approx 0.38$).

## 3.4 Turbulence modeling assessment via LES: vortical effects on propellant mixing

The present LES employs a refined mesh based on the RANS grid. Local refinement is applied in regions of high flow complexity, where a finer resolution of approximately $\Delta = 0.125$ mm is used to adequately resolve the vortex structures. As a result, the LES computation uses a mesh with about 6.48 million cells. Bounded second-order schemes are employed in the LES framework to reduce numerical diffusion and better resolve turbulent scales [41]. To quantify the resolution of turbulent flow across the computational domain, a measure $R \in [0,1]$ of the turbulence resolution is defined [51]: $R = k_{res}/(k_{res}+k_{sgs})$, where $k_{res} = \frac{1}{2}\langle(\boldsymbol{u}-\langle\boldsymbol{u}\rangle)\cdot(\boldsymbol{u}-\langle\boldsymbol{u}\rangle)\rangle$ is the resolved turbulent kinetic energy and $k_{sgs}$ is the subgrid-scale turbulent kinetic energy. High $R$ values mean that most of the turbulence is directly captured by the grid, while lower $R$ values indicate that a larger portion of the turbulence is modeled by the subgrid-scale model. Following Pope’s criterion, a region with $R \geqslant 0.8$ is considered adequately resolved for LES [51]. Figure 11 shows the distribution of $R$ on an axial cross-section. Most of the computational domain exhibits $R$ values close to 1, indicating that the grid directly resolves nearly all turbulent kinetic energy. Only a small region in the upstream combustion chamber shows slightly lower $R$ values. The transverse slice at 2 mm from the chamber head is selected for detailed examination, since the vortex scales in this upstream region are generally smaller and thus require finer grid resolution. Some localized areas also exhibit reduced $R$, but few cells fall below 0.8. The present mesh quality is deemed acceptable for the objectives of this study.

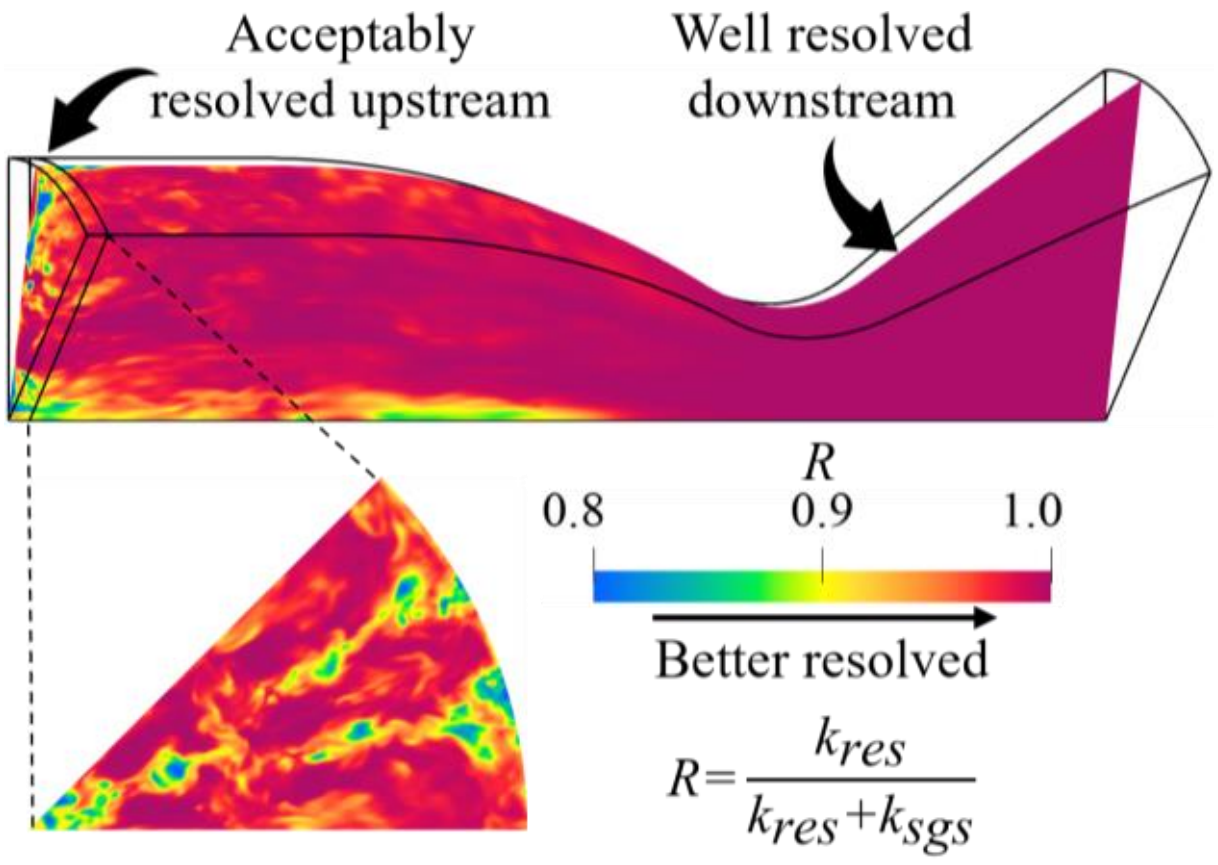

Fig.11. Contour of the resolved turbulence kinetic energy ratio $R$ from the LES simulation, with $R > 80\%$ in most of the region, indicating acceptable flow resolution quality.

This study applies LES to the three representative cases at $T_O$ = 263 K, 293 K, and 323 K, to examine how instantaneous vortices affect the propellant mixing. Figure 12 presents the mixture fraction and temperature fields for these three cases. Each sub-figure includes time-averaged contours to facilitate a direct comparison with the preceding RANS results. The instantaneous LES fields reveal fine-scale flow structures. Spatially, the temperature-dependent variation in propellant distribution is consistent with the RANS predictions: higher temperatures lead to stronger spatial stratification, trapping more oxidizers in the chamber core and pushing the fuel toward the periphery. Additionally, the LES results similarly capture the change in temperature fields at elevated $T_O$, characterized by a temperature increase in the periphery region and a corresponding drop in the engine center, as illustrated in Fig. 12(c). More LES images are given in the Supplementary Material.

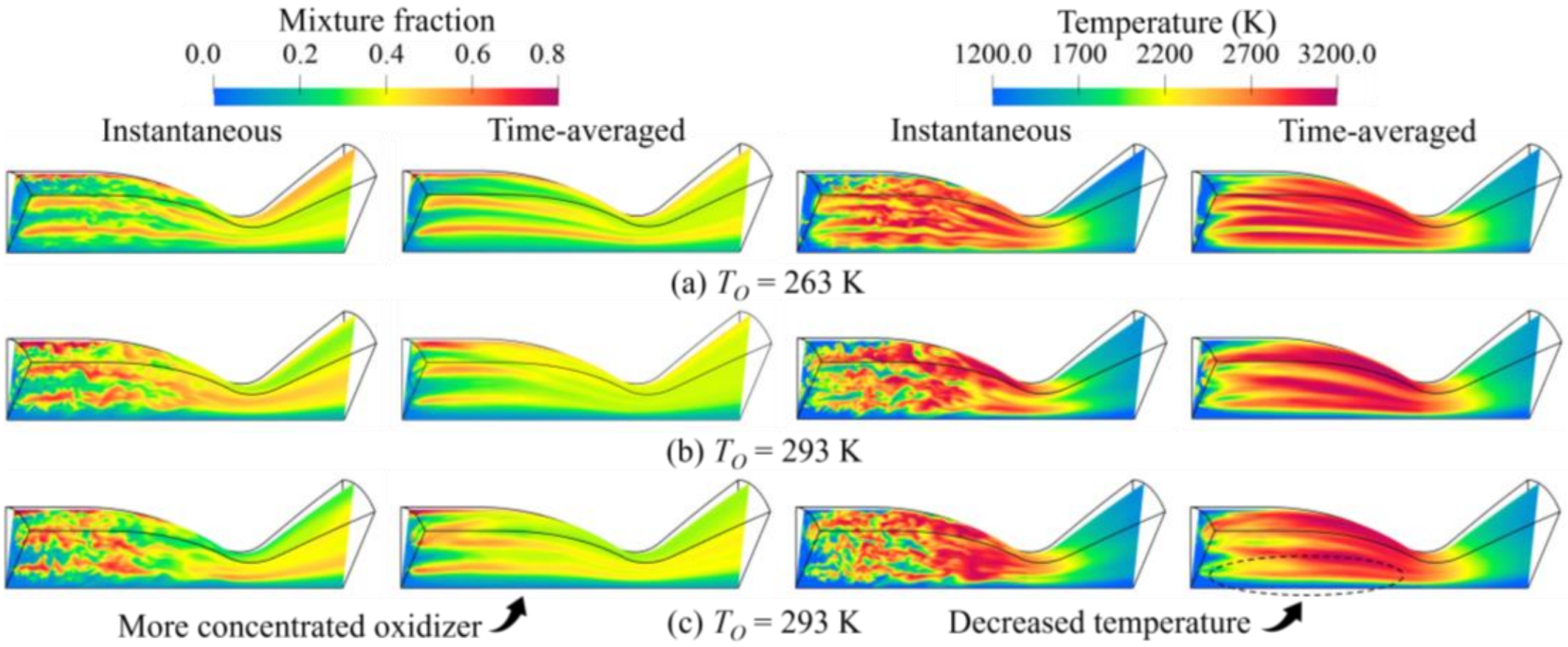

Fig.12. Distributions of instantaneous and time-averaged mixture fraction and temperature under different oxidizer temperatures $T_O$ from LES simulations: (a) nonideal conditions with lower $T_O$; (b) ideal condition with moderate $T_O$; (c) nonideal conditions with higher $T_O$.

Figure 13 illustrates the transverse flow fields and oxidizer distributions at 2 mm from the chamber end (the spray injection face) for the three $T_O$ from LES simulations. To provide a closer inspection of the flow field details under different $T_O$, zoomed-in views are presented in each panel. As $T_O$ increases, the oxidizer gradually concentrates toward the central region, which is consistent with previous RANS calculation results. Benefiting from the more detailed flow field information obtained through LES, it can be observed that the gas flow direction has a significant influence on the oxidizer distribution. At the lower oxidizer temperature of $T_O = 263$ K, the oxidizer flows outward along the primary trajectories of the droplets in the impinging sprays, as the initial momentum of the liquid phase dominates the gas-phase flow. With increasing $T_O$, the accelerated oxidizer vaporization significantly enhances gas-phase turbulence. At $T_O = 323$ K, the outward flow from the central region to the periphery becomes increasingly complex, generating vortical structures that restrict the outward transverse spreading of the central gas flow.

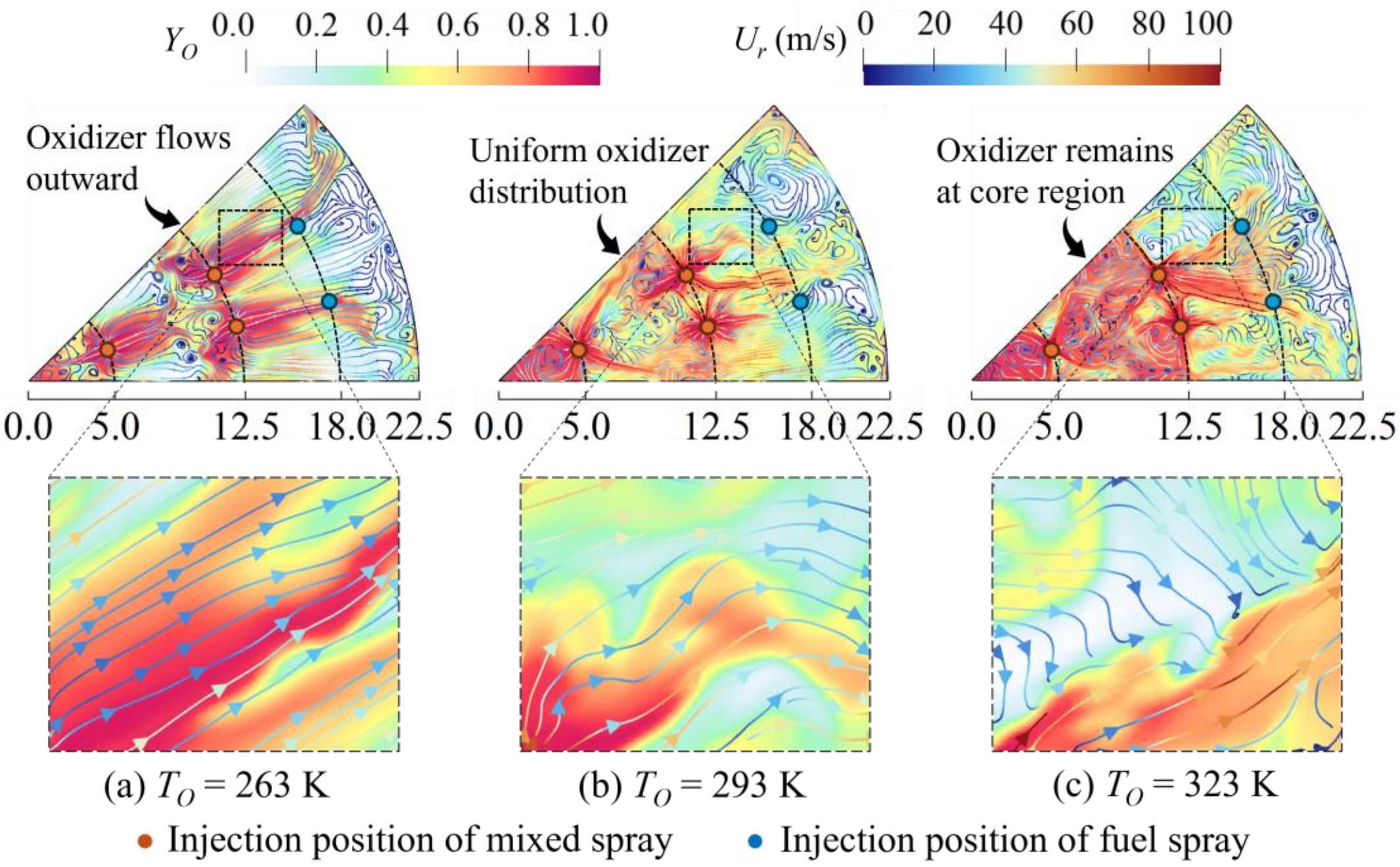

Fig.13. Transverse flow fields and oxidizer distributions at 2 mm from the chamber end face under different oxidizer temperatures $T_O$ from LES simulations: (a) nonideal conditions with lower $T_O$; (b) ideal condition with moderate $T_O$; (c) nonideal conditions with higher $T_O$.

## 3.5 Manipulation of “NTC” behavior by propellant injection strategy

The explanation proposed in this work suggests that the effect of propellant temperature on combustion efficiency is essentially governed by its influence on the spatial distribution of propellants within the chamber. The fundamental factor determining combustion efficiency is whether the oxidizer in the central region can effectively mix with the wall-cooling fuel. To further substantiate this interpretation, the propellant injection strategy is computationally modified by varying two parameters: the mass fraction of pre-mixed droplets in the mixed spray ($\varphi$) and the mass fraction of wall-cooling fuel relative to the total fuel ($R_C$).

As a prescribed parameter in the injection model, $\varphi$ characterizes the non-uniform mixing within the spray generated by impinging fuel and oxidizer jets. While the actual fuel-oxidizer distribution is governed by the jet impingement, $\varphi$ is varied in this study solely to computationally demonstrate the effect of such non-uniform mixing on combustion efficiency. As illustrated in Fig. 14(a), when $\varphi = 1.00$, the spray is composed entirely of pre-mixed droplets. With decreasing $\varphi$, the pre-mixed droplets gradually decrease, while the pure oxidizer and pure fuel droplets on either side of the spray progressively increase. Figure 14(b) presents the combustion efficiency as a function of oxidizer temperature for different $\varphi$. Across all $\varphi$ values, combustion efficiency exhibits a similar non-monotonic trend. As $\varphi$ decreases, the peak efficiency shifts to higher $T_O$, while the maximum combustion efficiency increases. To examine the underlying mechanism, the transverse distributions of mixture fraction at the end of chamber section are compared for the peak-efficiency cases. When $\varphi = 1.00$, the mixture fraction ($\xi$) varies significantly between the central and periphery regions. As $\varphi$ decreases, the mixture fraction distribution becomes more uniform, with less residual fuel in the periphery and $\xi$ values approaching the stoichiometric value ($\xi_{st}$). This improvement is attributed to the fact that the oxidizer-rich side of the mixed sprays is oriented toward the chamber periphery (see Figures 2 and 4 again for the injection setup), and a lower $\varphi$ directs more oxidizer toward the wall, effectively mitigating the fuel-richness in the periphery caused by the wall-cooling sprays.

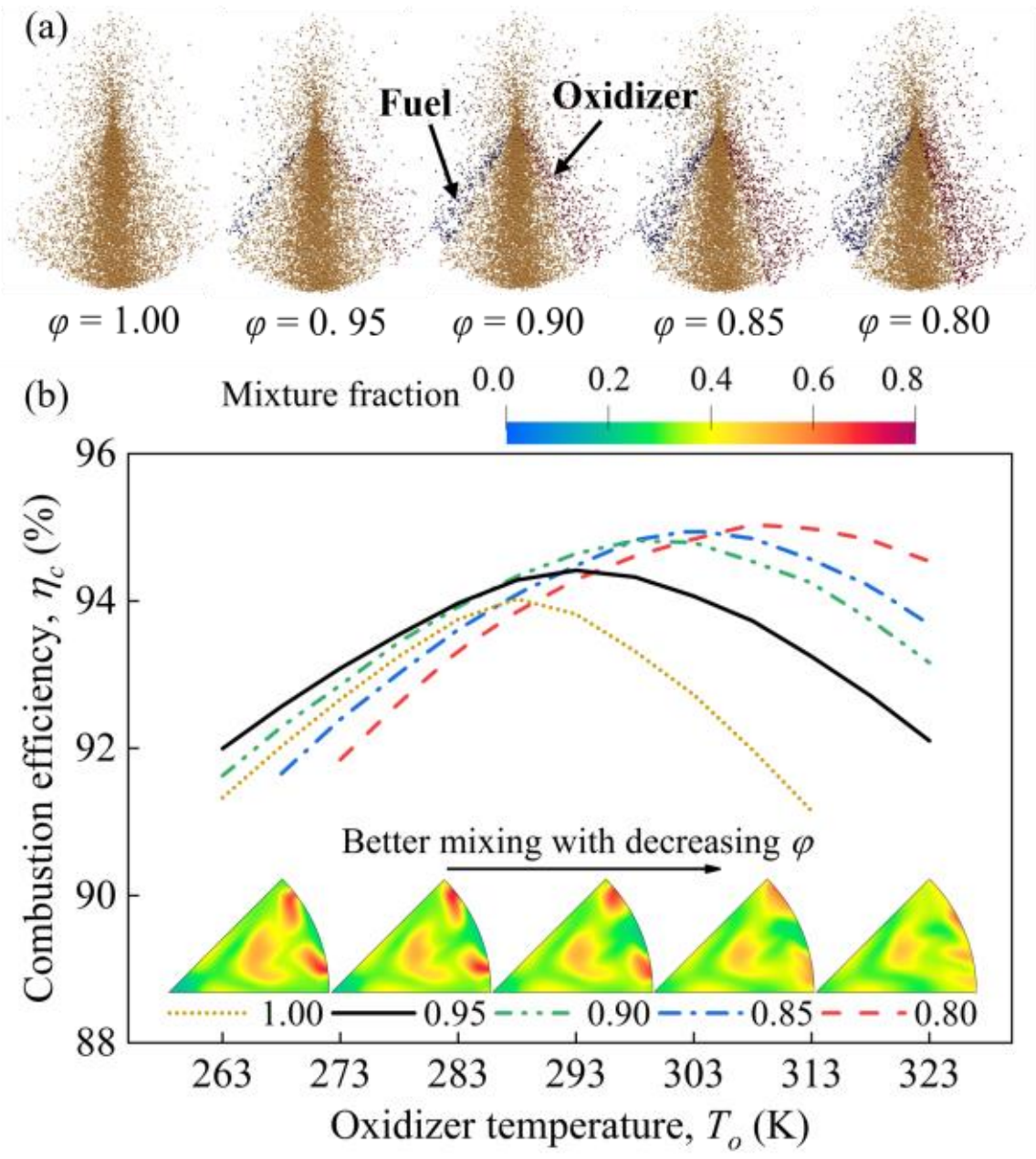

Fig.14. Effect of the pre-mixed droplet mass fraction $\varphi$ on (a) the droplet distribution within the mixed spray and (b) the combustion efficiency as a function of oxidizer temperature, including the transverse mixture fraction distribution at the end of the chamber section for the peak-efficiency cases.

Figure 15(a) illustrates the propellant droplet distributions within the chamber by varying $R_C$. As $R_C$ decreases, the fuel droplets (blue particles) directed toward the chamber wall are reduced, with the removed portion being evenly redistributed to the three inner mixed sprays (red particles). $R_C = 0\%$ represents no fuel for wall cooling. Figure 15(b) presents the combustion efficiency as a function of oxidizer temperature for different $R_C$ values. As $R_C$ decreases, the peak efficiency initially rises, reaching a maximum at $R_C = 8\%$. When $R_C$ vanishes, the “NTC” and “NTD” behavior disappears, and the combustion efficiency increases monotonically with temperature. This critical transition confirms that the wall-cooling fuel spray is essential for triggering the “NTC” behavior, consistent with our earlier explanation. The transverse mixture fraction distributions for the peak-efficiency cases are also shown in Fig. 15(b). Reducing $R_C$ significantly decreases the fuel concentration in the periphery and shifts the distribution inward. This improves fuel-oxidizer mixing within the combustion chamber, resulting in a more uniform $\xi$ field across the cross-section and consequently enhancing the combustion efficiency.

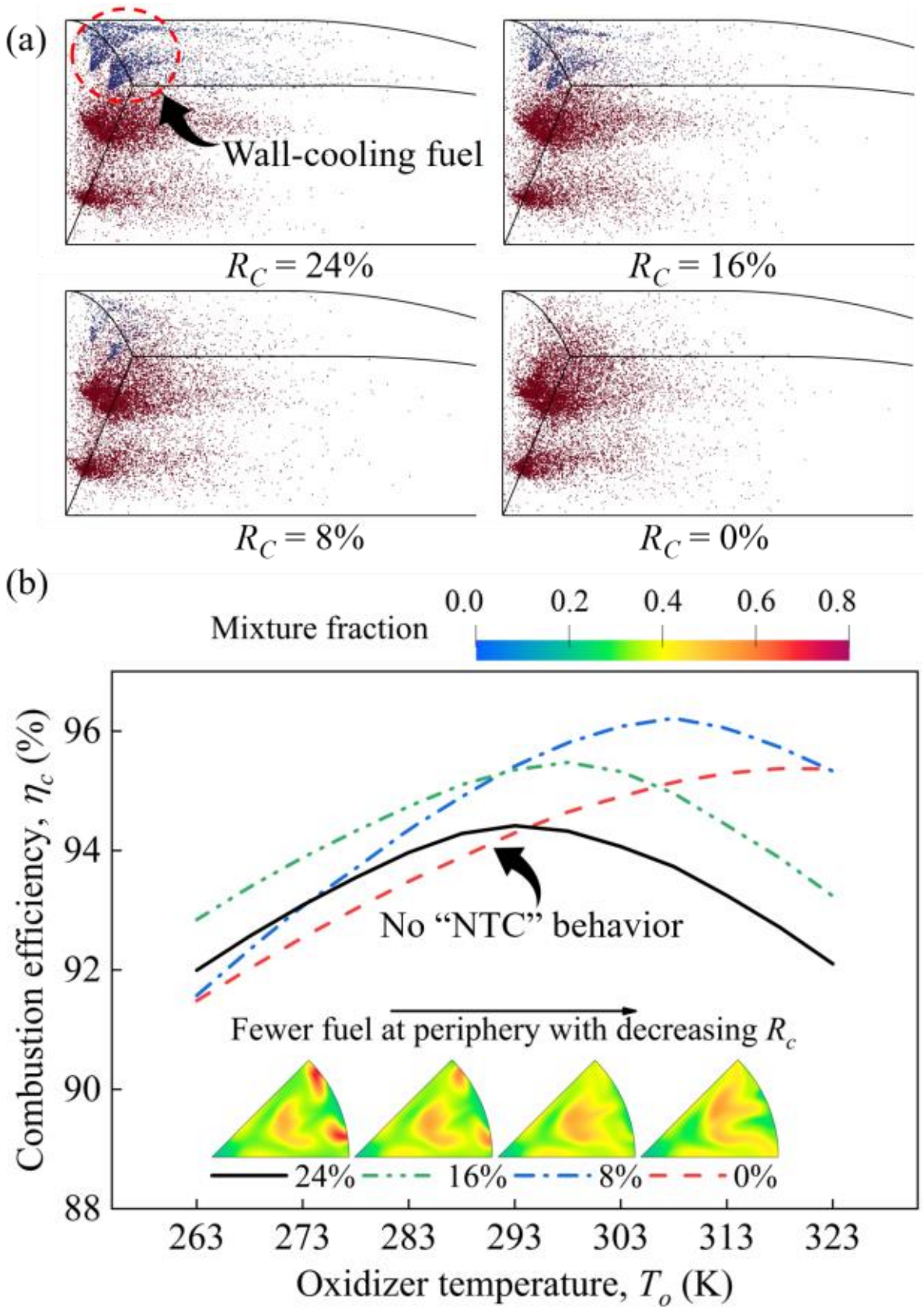

Fig.15. Effect of wall-cooling fuel mass fraction $R_c$ on (a) the propellant droplet distribution and (b) the combustion efficiency as a function of oxidizer temperature, including the transverse mixture fraction distribution at the end of the chamber section for the peak-efficiency cases.

## 4 Conclusion

In this study, the experimentally observed “negative temperature coefficient (NTC)” behavior of combustion efficiency and specific impulse was computationally reproduced by using the Eulerian-Lagrangian simulation incorporating a finite-rate liquid-phase reaction model. The simulation results substantiate our hypothesis for this “NTC” behavior. Elevating the propellant temperature enhances the liquid-phase hypergolic reactions, which release a substantial amount of heat to accelerate the propellants’ evaporation in the central region, particularly the oxidizer’s evaporation due to its lower boiling point temperature. The transverse penetration of the oxidizer toward the fuel-rich periphery formed by the wall-cooling fuel sprays is accordingly suppressed. This degrades the combustion completeness in the multi-stage combustion and therefore reduces the combustion efficiency and specific impulse. Such a decrease in combustion efficiency with rising propellant temperature in a certain range is referred to as the “negative temperature coefficient (NTC)” behavior by the study. In some engines, such as the 490N engine in [7], the “NTC” behavior might appear as a “NTD”, the non-monotonic temperature dependence with the propellant temperature.

Parametric studies were carried out to show that the activation energy and pre-exponential factor of a simplified, one-step model of liquid-phase reactions significantly affect the sensitivity of combustion efficiency to propellant temperature and the peak-efficiency temperature, with the “NTC” behavior across all parameter combinations being observed and examined. Furthermore, the present Large Eddy Simulation substantiates the RANS calculation for three representative cases and provides finer flow structures of the oxidizer accumulation in the central region at elevated propellant temperatures. The parametric studies on injection strategies further support the proposed physical mechanism for the NTC behavior.

It should be noted that the present study has a few limitations due to the simplified modelling of relevant physicochemical processes, and the proposed mechanism for the “NTC” behavior needs further substantiation. The impinging jet atomization process is simplified by directly injecting pre-atomized sprays of premixed propellants, and therefore some key phenomena of hypergolic jet impingement, such as popping and separation, which are also strongly dependent on propellant temperature [10, 11], are not considered. Moreover, the one-step reaction mechanisms of the liquid- and gas-phase reactions cannot capture the detailed chemical kinetics of the MMH/NTO system. The film formation of the wall-cooling fuel on the chamber wall and its interaction with the combustion process was not considered in the study. Future studies will address these limitations and validate the proposed theoretical guidance for the hypergolic bipropellant combustion in orbit-maneuvering rocket engines.

# Supplementary materials

# for

## “Negative Temperature Coefficient” Behavior in Hypergolic Bipropellant Combustion for Orbit-Maneuvering Rocket Engines: The Critical Role of Liquid-Phase Reactions

Haoyu Ding[a] and Peng Zhang[a, *]

a. Department of Mechanical Engineering, City University of Hong Kong, Hong Kong, China

* Email: penzhang@cityu.edu.hk

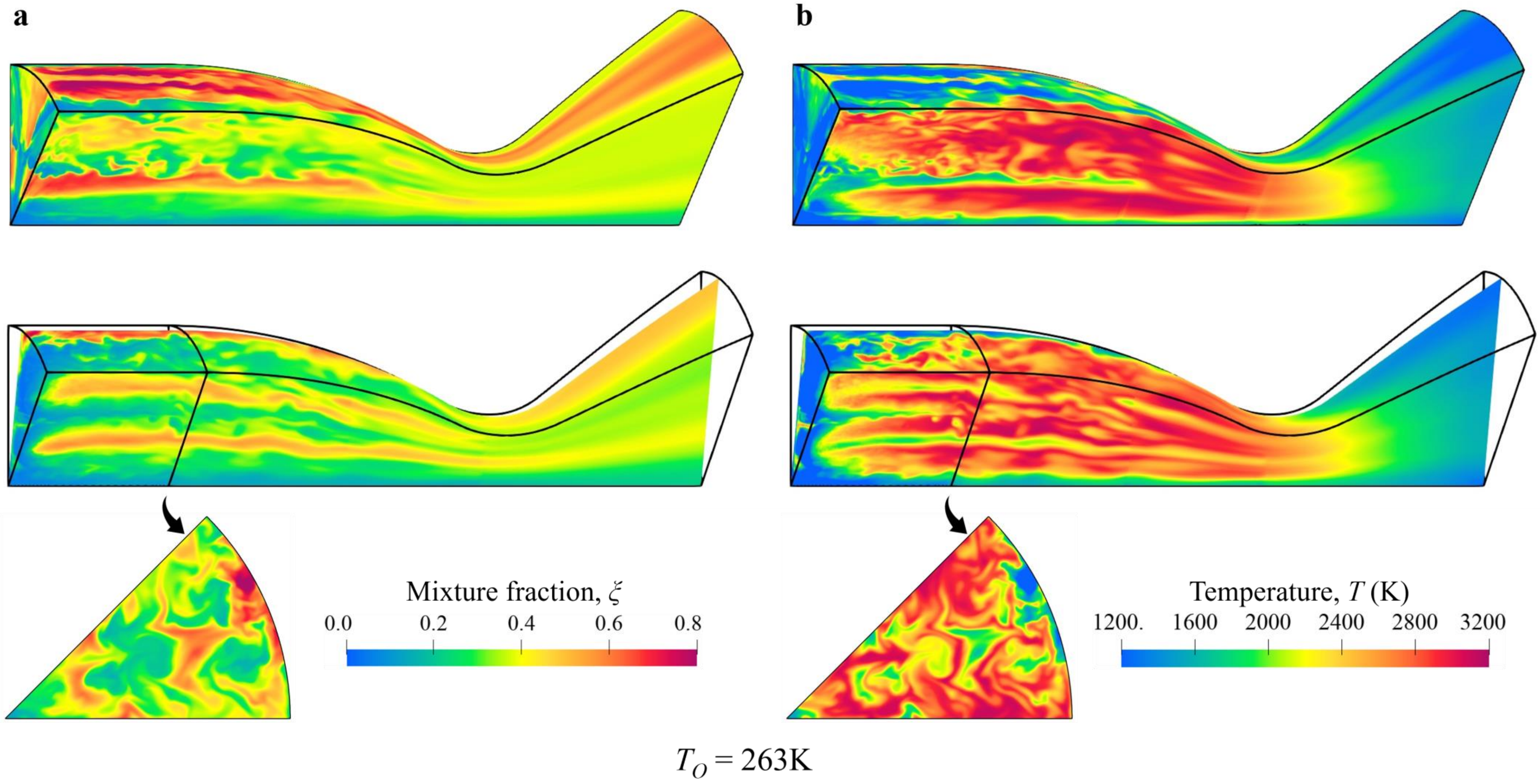

Fig. S1. Instantaneous LES results under a nonideal condition with lower oxidizer temperature $T_O$: (a) mixture fraction and (b) temperature. From top to bottom in each panel: surface contour of the combustion chamber, axial cross-section, and transverse cross-section.

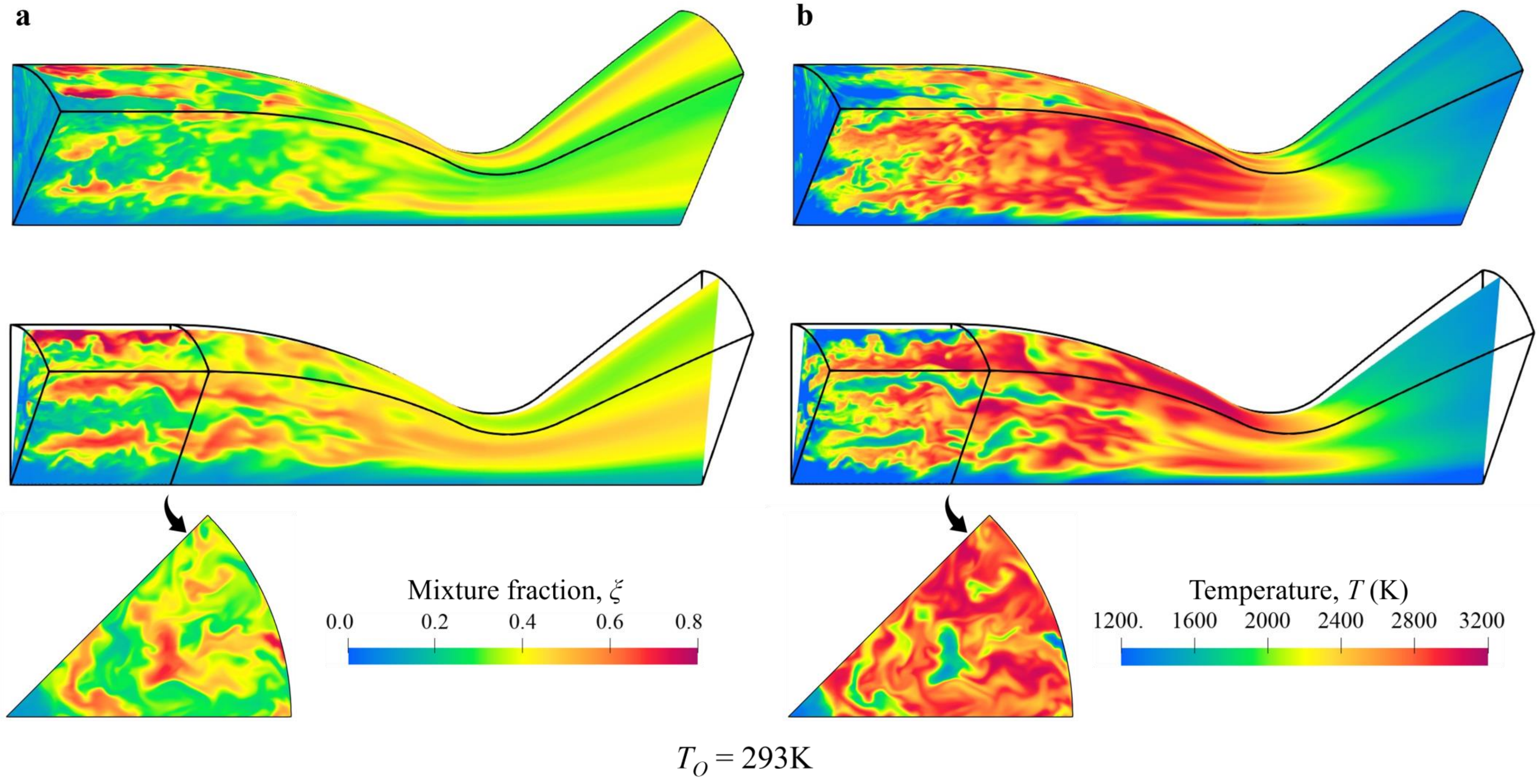

Fig. S2. Instantaneous LES results under the ideal condition with moderate oxidizer temperature $T_O$: (a) mixture fraction and (b) temperature. From top to bottom in each panel: surface contour of the combustion chamber, axial cross-section, and transverse cross-section.

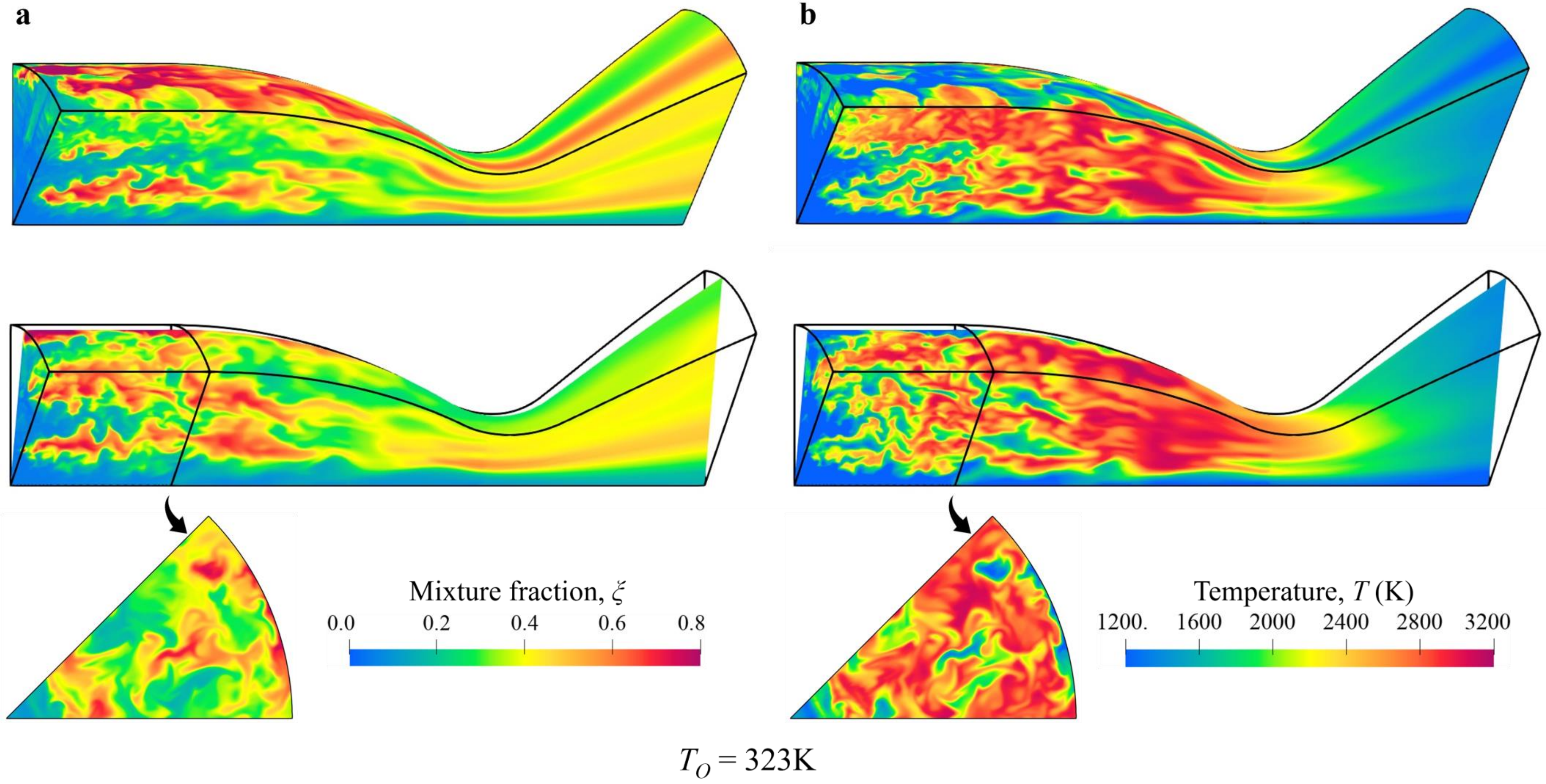

Fig. S3. Instantaneous LES results under a nonideal condition with higher oxidizer temperature $T_O$: (a) mixture fraction and (b) temperature. From top to bottom in each panel: surface contour of the combustion chamber, axial cross-section, and transverse cross-section.